\documentclass[aps,prd,twocolumn,superscriptaddress,nofootinbib,floatfix,preprintnumbers]{revtex4-1}

\usepackage[T1]{fontenc}
\usepackage{amsmath,amssymb,amsthm,bm}
\newtheorem{corollary}{Corollary}
\DeclareMathOperator{\Var}{Var}
\usepackage{graphicx}
\usepackage[usenames,dvipsnames]{xcolor}
\usepackage{booktabs,dcolumn,tabularx}
\usepackage{enumitem}
\usepackage{comment}
\usepackage{tikz}
\usetikzlibrary{arrows.meta,positioning,fit,backgrounds,calc,decorations.pathmorphing}
\usepackage[colorlinks = true,linkcolor = blue,urlcolor  = blue,citecolor = blue,anchorcolor = blue]{hyperref}
\usepackage[capitalise,nameinlink]{cleveref}
\crefname{equation}{Eq.}{Eqs.}
\crefname{figure}{Fig.}{Figs.}
\crefname{section}{Sec.}{Secs.}
\crefname{appendix}{Appendix}{Appendices}
\crefname{table}{Table}{Tables}
\AtBeginDocument{%
  \crefname{appsec}{Appendix}{Appendices}%
  \Crefname{appsec}{Appendix}{Appendices}%
}

\newtheorem{proposition}{Proposition}
\newtheorem{lemma}{Lemma}
\theoremstyle{remark}
\newtheorem*{remark}{Remark}
\newcommand{\ket}[1]{\lvert #1\rangle}
\newcommand{\bra}[1]{\langle #1\rvert}
\newcommand{\braket}[2]{\langle #1|#2\rangle}

\newcommand{\Iket}{\ket{I}}
\newcommand{\TFD}{\mathrm{TFD}}
\newcommand{\beff}{\beta_{\mathrm{eff}}}
\newcommand{\Sth}{S_{\mathrm{th}}}
\newcommand{\dsec}{D_{\mathbb{Z}_4}}
\newcommand{\cS}{\mathcal{S}}
\newcommand{\cN}{\mathcal{N}}
\newcommand{\tr}{\operatorname{Tr}}
\newcommand{\Egap}{E_{\mathrm{gap}}}
\newcommand{\Esyk}{E_0^{\mathrm{SYK}}}
\newcommand{\one}{\mathrm{1\hspace{-0.26em}l}}

\begin{document}

\preprint{APCTP Pre2026 - 019}

\title{Toward quantum simulation of holographic ground states: costs and limits of sample-based Krylov quantum diagonalization for the Maldacena--Qi model}

\author{Ashutosh Tripathi}
\email{ashutosh.tripathi@apctp.org}
\affiliation{Asia Pacific Center for Theoretical Physics, Pohang 37673, Republic of Korea}

\author{Mart\'i Berenguer}
\email{marti.berenguer@apctp.org}
\affiliation{Asia Pacific Center for Theoretical Physics, Pohang 37673, Republic of Korea}

\author{Hyun-Sik Jeong}
\email{hyunsik.jeong@apctp.org}
\affiliation{Asia Pacific Center for Theoretical Physics, Pohang 37673, Republic of Korea}
\affiliation{Department of Physics, Pohang University of Science and Technology, Pohang 37673, Republic of Korea}

\begin{abstract}
Sample-based Krylov quantum diagonalization (SKQD) is a hybrid method: a quantum computer samples bitstrings from time-evolved copies of a simple state, and a classical computer diagonalizes the Hamiltonian in their span. SKQD is efficient only if the ground state is concentrated on few bitstrings. We study this requirement in the Maldacena--Qi (MQ) model of two coupled SYK clusters with $N$ Majorana fermions each, whose ground state at large $N$ and weak coupling is dual to an eternal traversable wormhole. By pairing Majorana fermions across the two sides into complex fermions, we identify a qubit encoding in which every bitstring corresponds to a Majorana string of definite operator size. This directly connects the sampling cost of SKQD to the operator-size distribution of the ground state. The minimum number of bitstrings capturing a fixed fraction of the ground-state weight, a lower bound on the cost of any selected-subspace method, grows as $K_\epsilon\sim e^{Nh(f)}$ to leading exponential order under conditions supported by exact diagonalization (ED) up to $N=24$. Here $h(f)$ is the binary entropy and $f$ the mean operator size divided by $N$. For the MQ ground state, $f$ is set by the two-sided fermion correlator, which in the semiclassical regime decays exponentially with the renormalized wormhole length. Thus, \textit{the wormhole geometry directly controls the exponential sampling cost}. The cleanest gravitational regime is the least favorable for SKQD. Up to $N=20$, classical selected configuration interaction comes closer to the optimal subspace than SKQD, so we find no evidence of quantum advantage at accessible sizes; whether this changes beyond ED, at $N\gtrsim40$, remains open. On the IBM processor (\texttt{ibm\_marrakesh}), Krylov circuits barely beat random selection at $N=8$, while shallow, classically trained state-preparation circuits recover the dominant bitstrings at $N=8$ and 12.
\end{abstract}

\maketitle

%%%%%%%%%%%%%%%
%
%%%%%%%%%%%%%%%

\begin{figure*}[t]
\centering
\includegraphics[width=\textwidth]{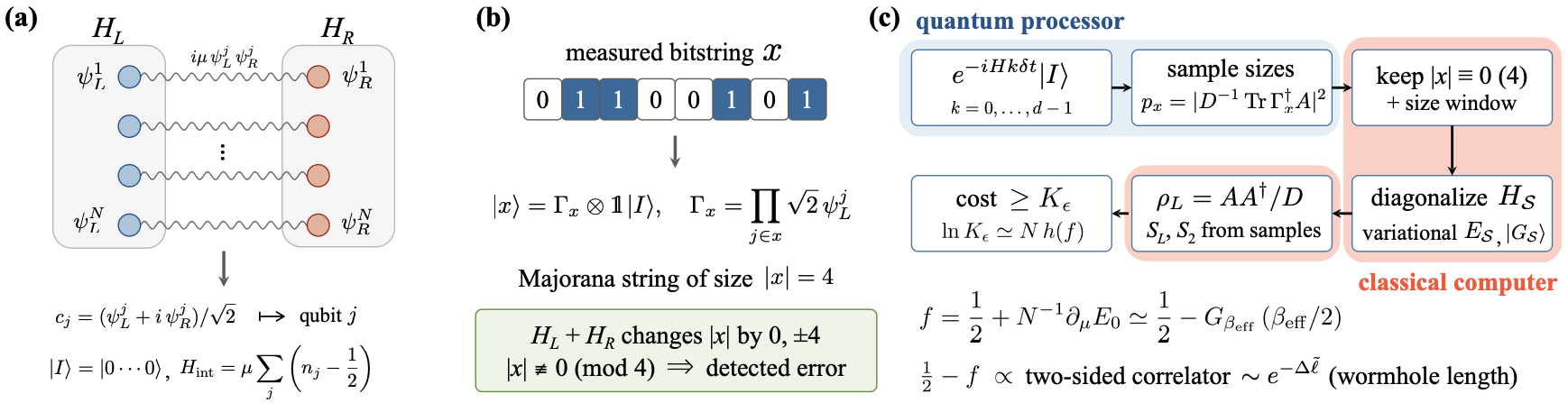}
\caption{(a) The Maldacena--Qi model: two SYK clusters coupled pairwise. Pairing $\psi_L^j$ and $\psi_R^j$ into a complex fermion $c_j$ maps the infinite-temperature TFD $\Iket$ to the qubit vacuum and makes the coupling diagonal. (b) In this encoding a computational-basis state is a Majorana string acting on one side, and its Hamming weight is the operator size. $H_L+H_R$ changes the size by $0$ or $\pm4$, so the $\mathbb Z_4$ charge $|x|\bmod4$ detects errors. (c) SKQD for the MQ ground state. Only the Krylov circuits run on the quantum processor; the entanglement is computed from the sampled vector, and the cost is bounded from below by the oracle subspace size $K_\epsilon$, whose exponent is fixed asymptotically by the mean size fraction $f$. The approximate form of $f$ in panel (c) holds to the extent that $\ket G\simeq\ket{\TFD_{\beff}}$, and its relation to the wormhole length holds in the semiclassical regime.}
\label{fig:schematic}
\end{figure*}

%%%%%%%%%%%%%%%
%
%%%%%%%%%%%%%%%
\section{Introduction}
\label{sec:intro}

The Sachdev--Ye--Kitaev (SYK) model~\cite{SachdevYe1993,Kitaev2015,MaldacenaStanford2016,KitaevSuh2018} is a paradigmatic example of a quantum many-body system with a holographic dual. Its low-energy dynamics is governed by Jackiw--Teitelboim
gravity in nearly-AdS$_2$~\cite{MaldacenaStanfordYang2016}, and its strongly chaotic, all-to-all interactions make it a natural place for exploring the relations between quantum many-body physics and quantum information. These properties have motivated substantial efforts to simulate SYK-type models on quantum devices~\cite{GarciaAlvarez2017, Babbush2019,Luo2019,Asaduzzaman2024}. Much of this effort has focused on \emph{dynamics}: scrambling, operator growth, and wormhole-inspired teleportation protocols~\cite{GaoJafferis2021,Brown2023,Nezami2023, Schuster2022}, including experiments on small devices whose interpretation has been debated~\cite{Jafferis2022,Kobrin2023}. Static properties of holographic states, such as the ground state of a coupled system and its entanglement, have received much less attention from the quantum-algorithm side, even though they carry the cleanest geometric information.

The Maldacena--Qi (MQ) model~\cite{MaldacenaQi2018} couples two SYK clusters with a bilinear term. Its ground state is gapped, close to a thermofield double (TFD) at an effective inverse temperature $\beta_{\rm eff}$, and in the large-$N$, weak-coupling limit it is dual to an eternal traversable wormhole in global AdS$_2$. Preparing it on a quantum computer is hard. Variational circuits have been studied only for small systems~\cite{Su2021}, while feedback-based algorithms stall when started from product states unless imaginary-time steps are added~\cite{Pexe2026}. The wormhole description is best understood in the large-$N$ limit, which has motivated extensive studies of its chaotic properties \cite{Nosaka:2020nuk,Berenguer:2025nmx}, cooling protocols \cite{Maldacena:2019ufo,Schuster2025Cooling} and out-of-equilibrium dynamics \cite{Zhang:2020szi,Berenguer:2024qvl}. At finite $N$, however, classical exact diagonalization is limited to a few tens of Majoranas per side~\cite{MaldacenaQi2018,GarciaGarcia2019, PluggeLantagneFranz2020,AletHanadaJevickiPeng2021,SantosSuarez2026}; in the basis used below it has reached $N=26$~\cite{AletHanadaJevickiPeng2021}.

Quantum diagonalization methods offer a different route. In sample-based approaches, a quantum processor only supplies a set of computational-basis configurations, and the Hamiltonian is diagonalized exactly in their span on a classical computer~\cite{Kanno2023,RobledoMoreno2025,Sugisaki2025,MikkelsenNakagawa2025}. Sample-based Krylov quantum diagonalization (SKQD)~\cite{Yu2025SKQD} draws these configurations from real-time evolved Krylov states, so it needs neither variational optimization nor state preparation beyond a simple reference.
In this way it combines the convergence guarantee of Krylov quantum diagonalization (KQD)~\cite{ParrishMcMahon2019,StairHuangEvangelista2020,Motta2020,CortesGray2022,EpperlyLinNakatsukasa2022,Yoshioka2025}, whose matrix elements are sensitive to shot noise, with the noise resilience of sample-based diagonalization, whose accuracy depends on which state is sampled (\cref{tab:methods}).
It is efficient when the ground state is concentrated on few configurations, and it has been applied to chemistry, impurity models, the nuclear shell model, and lattice gauge theories~\cite{Yu2025SKQD,RobledoMoreno2025, Rosanowski2025,Piccinelli2025,kardashin2026samplebasedkrylovdiagonalization}. Nevertheless, its limitation is equally clear: when the ground-state weight is spread over exponentially many configurations, the sampled subspace must be exponentially large~\cite{Reinholdt2025}. Whether this happens, and at what rate, depends on the physics of the state in the measurement basis.
The relevant questions are therefore how many configurations the sampled subspace must contain to capture the ground state to fixed accuracy, at what rate this number grows with $N$, and which physical quantity sets the rate.

\begin{table}[t]

\caption{Quantum diagonalization methods (\checkmark: advantage). KQD~\cite{ParrishMcMahon2019,StairHuangEvangelista2020,Motta2020,CortesGray2022,EpperlyLinNakatsukasa2022,Yoshioka2025} measures the overlap and Hamiltonian matrices $\tilde S_{jk}=\braket{\psi_j}{\psi_k}$, $\tilde H_{jk}=\bra{\psi_j}H\ket{\psi_k}$ of Krylov states $\ket{\psi_k}=e^{-iHk\,\delta t}\ket{\psi_0}$; shot noise in them can push the energy below the ground-state energy $E_0$. SQD~\cite{Kanno2023,RobledoMoreno2025} samples bitstrings $\cS$ from a trial state and diagonalizes $H$ exactly in their span ($H_\cS$): noise only changes $\cS$, but the accuracy depends on the trial state. SKQD~\cite{Yu2025SKQD} samples Krylov states and combines both advantages, but its convergence guarantee also requires a sparse ground state.}
\label{tab:methods}
\begin{ruledtabular}
\begin{tabular}{lccc}
 & KQD & SQD & SKQD \\
\hline
States & Krylov & trial & Krylov \\
Measured & $\tilde S$, $\tilde H$ & bitstrings & bitstrings \\
Eigenproblem & $\tilde Hv=E\tilde Sv$ & $H_\cS v=Ev$ & $H_\cS v=Ev$ \\
\hline
$E\ge E_0$ despite noise & $\times$ & \checkmark & \checkmark \\
Convergence guarantee & \checkmark & $\times$ & \checkmark \\
No sparsity needed & \checkmark & $\times$ & $\times$ \\
\end{tabular}
\end{ruledtabular}

\end{table}

In this work, we address these questions for the MQ ground state in a basis of definite operator size. There the rate is set by the mean operator size, that is, by the two-sided correlator that in the semiclassical regime measures the length of the dual wormhole. 

 We use the natural fermionic encoding in which computational-basis configurations have a direct interpretation in terms of operator size \cite{GarciaGarcia2019,SantosSuarez2026}. Pairing the Majorana fermions across the two sides into complex fermions, $c_j=(\psi_L^j+i\psi_R^j)/\sqrt2$, makes the infinite-temperature TFD state a product state and the MQ coupling diagonal. Every computational-basis state is then a Majorana string of definite operator size, so SKQD samples are samples of operator size. The known $\mathbb Z_4$ symmetry of the model becomes a diagonal, error-detecting constraint [\cref{fig:schematic}(b)].

Our main results are the following; \cref{fig:schematic} summarizes them.

\textbf{(i) \emph{Operator size sets the sampling cost}}. We prove that the participation entropy $S_1$ of any state in the relevant sector obeys $S_1\le Nh(f)+O(\ln N)$, where $h$ is the binary entropy and $f$ is the mean size fraction [\cref{fig:schematic}(c)]. For the ground state, the Hellmann--Feynman relation expresses this quantity directly in terms of the ground-state energy, $f=\frac12+N^{-1}\partial E_0/\partial\mu$, which for a TFD equals $\frac12-G_\beta(\beta/2)$, where $G_\beta(\beta/2)$ is the two-sided fermion correlator, which in the semiclassical regime measures the renormalized length of the wormhole. Exact diagonalization up to $N=24$ shows that the ground-state amplitudes are Porter--Thomas distributed within each size shell. As a result the first step of the bound is saturated up to a universal constant, and the oracle subspace size is predicted by the size distribution alone, to within $\pm6\%$ in $90\%$ of cases. Assuming that the size fluctuations are extensive and that the amplitude kurtosis within each shell stays bounded, which the data satisfy at the sizes we can test, we prove that the exponent of the oracle subspace, which bounds the cost of SKQD and of every other selected-subspace method from below, is $h(f)/\ln2$: short wormholes are exponentially sparse in the size basis, and the sparsity disappears as $e^{-2\Delta\tilde\ell}$ with the renormalized length $\tilde\ell$. This last statement concerns the size basis. For $\mu/J\lesssim0.16$ the participation entropy in the size basis exceeds the left--right entanglement, which is the participation entropy in the Schmidt basis.

\textbf{(ii) \emph{Finite $N$ is not yet large $N$.}} By comparing exact diagonalization with the large-$N$ Schwinger--Dyson equations, we find that finite-$N$ ground states can have significantly larger operator size than predicted by the large-$N$ saddle. This effect becomes pronounced when $\beta_{\rm eff}J$ is comparable to $N$, where the Schwarzian fluctuations are strong. At fixed size fraction, on the other hand, the oracle subspace still grows $1.4$--$2.2$ times faster than the asymptotic exponent at $N\le24$, because of an $O(\sqrt N)$ correction. Direct extrapolations from small systems are therefore unreliable in both directions, and the asymptotic cost exponent follows from the large-$N$ size fraction.

\textbf{(iii) \emph{Sparse interactions reduce the sampling cost, but change the structure of the ground state.}}
We extend the analysis to sparse SYK interactions, in which only a subset of the quartic couplings is retained. The mean operator-size fraction and the effective temperature remain close to their dense-model values, while the ground state becomes substantially more concentrated in the size basis. Unlike the dense case, however, the Porter--Thomas structure within fixed-size shells is no longer observed: the populated strings are strongly constrained by the underlying interaction structure. The entropy bound therefore ceases to be saturated, and the size distribution alone no longer predicts the oracle subspace with the same accuracy. Sparse interactions thus provide an additional source of configurational concentration beyond that associated with operator size.

\textbf{(iv) \emph{SKQD in practice.}} Emulations up to $N=20$ quantify the overhead of Krylov sampling relative to the ideal subspace. At $N=16$ they show that SKQD is insensitive to coarse Trotterization and that depolarizing noise costs signal shots but cannot lower the energy below $E_0$, while the $\mathbb Z_4$ check removes most noisy configurations. They also show that truncated subspaces systematically \emph{overestimate} the entanglement entropy. A comparison with classical selected configuration interaction (CI) shows that, up to $N=20$, a perturbatively selected classical subspace reaches a given fidelity with fewer configurations than SKQD; the shell structure that makes the cost predictable is visible to classical methods too. SKQD also needs five to ten shots per retained configuration. Gate counts place calculations near the frontier of exact diagonalization, $N\simeq40$ at $\beff J\simeq3$--$7$, in the early fault-tolerant regime, where they must be measured against classical selected CI and not only against exact diagonalization. Calibration runs on a superconducting processor (\Cref{sec:hardware}) show that shallow state preparation, rather than Krylov evolution, is the viable route on present hardware.

The paper is organized as follows. \Cref{sec:model} reviews the MQ model and explains why its ground state and entanglement are the right targets. \Cref{sec:skqd} summarizes SKQD and its convergence conditions. \Cref{sec:sizebasis} develops the size-basis formulation, and \cref{sec:cost} derives the cost bound and its holographic meaning. \Cref{sec:results} presents numerical results, \cref{sec:resources} discusses resources and the regime where SKQD can go beyond exact diagonalization, \Cref{sec:hardware} reports calibration runs on superconducting hardware, and \cref{sec:discussion} concludes.

%%%%%%%%%%%%%%%
%
%%%%%%%%%%%%%%%
\section{The Maldacena--Qi model}
\label{sec:model}

\subsection{Hamiltonian and conventions}
The MQ model consists of two copies, $L$ and $R$, of the $q=4$ SYK model, each containing $N$ Majorana fermions, coupled through a bilinear term~\cite{MaldacenaQi2018}:
\begin{gather}
H=H_L+H_R+i\mu\sum_{j=1}^{N}\psi_L^j\psi_R^j ,\label{eq:H}\\
H_a=\sum_{i<j<k<l}J_{ijkl}\,\psi_a^i\psi_a^j\psi_a^k\psi_a^l,\qquad
\overline{J_{ijkl}^2}=\frac{3!\,J^2}{N^3}.\nonumber
\end{gather}
We use $\{\psi_a^i,\psi_b^j\}=\delta_{ab}\delta^{ij}$, and consider identical realizations of the random couplings on the two sides, $J^R_{ijkl}=J^L_{ijkl}$. We set units $J=1$ unless stated otherwise. Each side has Hilbert-space dimension $D=2^{N/2}$, so the full system has dimension $2^N$. Disorder averages are over the Gaussian couplings $J_{ijkl}$.

A particularly useful state of the coupled system is the
infinite-temperature thermofield double (TFD), denoted by
$\ket{I}$. It is defined by
\begin{equation}
(\psi_L^j+i\psi_R^j)\Iket=0,\qquad j=1,\dots,N .
\label{eq:Idef}
\end{equation}
It is maximally entangled between $L$ and $R$ and, for identical couplings, satisfies $(H_L-H_R)\Iket=0$. The finite-temperature TFD state is obtained by evolving $\Iket$ in imaginary time with the Hamiltonian of one SYK cluster:
\begin{equation}
\ket{\TFD_\beta}=\sqrt{D/Z(\beta)}\;e^{-\beta H_L/2}\Iket,
\label{eq:tfd}
\end{equation}
with $Z(\beta)=\tr e^{-\beta H_L}$. Tracing out either side gives the thermal density matrix of a single SYK model. Consequently, the left--right entanglement entropy of the TFD equals the thermal entropy $\Sth(\beta)$ of a single SYK model.

\subsection{Low-energy physics and the gravitational dual}
For $\mu\ll J$ and $N\to\infty$, the coupled system flows to a gapped phase whose low-energy dynamics is governed by the two Schwarzian modes of the decoupled SYK models, now locked by the coupling~\cite{MaldacenaQi2018}. Writing $\Delta=1/q$ for the
fermion scaling dimension, the energy gap and the
corresponding effective inverse temperature scale as
\begin{equation}
\Egap\propto\mu^{1/(2-2\Delta)}\,J^{(1-2\Delta)/(2-2\Delta)},\qquad
\beff\propto\Egap^{-1}.
\label{eq:scaling}
\end{equation}
In particular, for $q=4$ the gap scales as $\Egap\propto\mu^{2/3}$. The ground state is well approximated by a TFD state at an effective temperature, $\ket{\TFD_{\beff}}$, with an overlap whose logarithm is extensive in $N$ but has a small coefficient~\cite{MaldacenaQi2018}. 

In the gravitational description, this low-temperature phase corresponds to an eternal traversable wormhole in global AdS$_2$~\cite{MaldacenaQi2018}. The coupling between the two SYK systems plays the role of the negative-energy source that supports the wormhole, as in the construction of Gao, Jafferis, and Wall~\cite{GaoJafferisWall2017,MaldacenaStanfordYang2017}. At finite temperature, the model exhibits a first-order transition, analogous to the Hawking--Page transition, between the wormhole phase and a phase of two weakly coupled black holes~\cite{MaldacenaQi2018,QiZhang2020,Maldacena:2019ufo,Berenguer:2024qvl,Berenguer:2025nmx}.

Correlations between the two boundaries encode the distance separating them. In particular, the two-sided correlator of an operator of scaling dimension $\Delta$ is determined by the bulk propagator between
the two boundaries and, at large renormalized separation, behaves as
\begin{equation}
\langle\psi_L\psi_R\rangle\propto e^{-\Delta\,\tilde\ell},
\label{eq:geodesic}
\end{equation}
where $\tilde\ell$ is the renormalized geodesic length between the two boundaries~\cite{MaldacenaQi2018, LinMaldacenaZhao2019,HarlowJafferis2020}. For light fields, such as the fermions with $\Delta=1/4$, this is the asymptotic form of the propagator rather than a geodesic approximation, and it applies when $\tilde\ell$ is large. This correlator will reappear in \cref{sec:cost} as the quantity that sets the classical cost of SKQD.

\subsection{Why the ground state and its entanglement}
\label{sec:why}
The ground state $\ket{G}$ of the MQ model is a particularly interesting target for quantum simulation for three related reasons. First, the gap protects it: for $T\ll\Egap$ the thermal state of $H$ is dominated by $\ket{G}$, so the low-temperature phase is dominated by a single pure state. This is not true of a single SYK model, whose many-body spectrum near the edge is exponentially dense and whose holographic regime requires $N\to\infty$ before $T\to0$.

Second, $\ket{G}$ has a direct geometric interpretation. In the regime where it is well approximated by $\ket{\TFD_{\beff}}$, it describes the connected two-sided geometry of the eternal traversable wormhole.

Third, its entanglement therefore carries information about the bulk geometry. In particular, the left--right entanglement entropy of the
ground state is related to the thermal entropy of one SYK cluster at the effective temperature:
\begin{equation}
S_L(G)\simeq\Sth(\beff).
\label{eq:SLSth}
\end{equation}
In the conformal regime, the thermal entropy approaches
the Bekenstein--Hawking value $Ns_0+\dots$ with $s_0\simeq0.2324$ for $q=4$~\cite{Kitaev2015,MaldacenaStanford2016}.

At the couplings most accessible to SKQD, $\beff J\approx3$--$7$, $S_L$ is still above $Ns_0$: at $N=24$, $S_L/S_{\max}=0.89$ and $0.77$ for $\mu=0.32$ and $0.16$, against $Ns_0/S_{\max}=0.67$, with $S_{\max}=\frac N2\ln2$. Moreover, the left--right bipartition is the physically meaningful one from the gravitational perspective, since a subset of Majoranas within one SYK has no spatial interpretation in $0+1$ dimensions. Ground-state entanglement in coupled SYK models has been studied by exact diagonalization and large-$q$ methods in Refs.~\cite{Chen:2019qqe,AletHanadaJevickiPeng2021}, and eigenstate entanglement of a single SYK model in Refs.~\cite{LiuChenBalents2018,HuangGu2019}.

These properties make the MQ ground state a natural state in which to investigate the relationship between the structure of a holographic state and the resources required to represent it on a quantum computer. In the following sections, we will use its operator-size distribution to quantify this representation cost and relate it to the geometric information carried by the two-sided correlator.

%%%%%%%%%%%%%%%
%
%%%%%%%%%%%%%%%
\section{Sample-based Krylov quantum diagonalization}
\label{sec:skqd}

\subsection{Algorithm}
Krylov quantum diagonalization (KQD) is a hybrid quantum-classical
algorithm that uses real-time evolution to construct a subspace
containing an approximation to the ground state of a Hamiltonian
$H$. Starting from a reference state $\ket{\psi_0}$, it generates
the Krylov states
\begin{equation}
\ket{\psi_k}=e^{-iHk\,\delta t}\ket{\psi_0},\qquad k=0,\dots,d-1.
\label{eq:krylov}
\end{equation}
Conventional KQD estimates the overlap and Hamiltonian
matrices $\braket{\psi_k}{\psi_{k'}}$ and $\bra{\psi_k}H\ket{\psi_{k'}}$ on a quantum processor, and then solves the generalized eigenvalue problem classically~\cite{ParrishMcMahon2019,StairHuangEvangelista2020,Motta2020,CortesGray2022, EpperlyLinNakatsukasa2022}. It has been demonstrated for lattice models with up to 56 sites~\cite{Yoshioka2025}. Although this approach can converge without requiring the ground state to be sparse in any particular basis, the estimation of the matrix elements introduces statistical errors that can compromise the result. In particular, shot noise can lead to estimated energies below the exact ground-state energy $E_0$.

Sample-based Krylov quantum diagonalization (SKQD)~\cite{Yu2025SKQD} avoids this problem by replacing the estimation of matrix elements with computational-basis sampling of the same Krylov states, following quantum-selected configuration interaction~\cite{Kanno2023} and sample-based quantum diagonalization (SQD)~\cite{RobledoMoreno2025}. The algorithm proceeds as follows:
\begin{enumerate}[leftmargin=1.4em,itemsep=0pt,topsep=3pt]
\item Prepare the Krylov states $\ket{\psi_k}$ for $k=0,\dots,d-1$ with $\delta t\simeq\pi/(E_{\max}-E_0)$, where $E_{\max}$ is the largest eigenvalue of $H$, and measure $M$ bitstrings from each state.
\item Discard or repair bitstrings that violate known symmetries (configuration recovery).
\item Form the union $\cS$ of the retained bitstrings and the projected Hamiltonian $H_\cS=P_\cS HP_\cS$.
\item Diagonalize $H_\cS$ classically. The lowest eigenpair gives a variational energy $E_\cS\ge E_0$ and an explicit sparse vector $\ket{G_\cS}=\sum_{x\in\cS}g^\cS_x\ket{x}$.
\end{enumerate}
Because the quantum processor only supplies \emph{which} configurations enter $\cS$, while all matrix elements are computed exactly, SKQD is variational and insensitive to errors that only reweight correct configurations. It also avoids the ill-conditioning of the KQD generalized eigenvalue problem under shot noise.

\subsection{Convergence conditions and their status for SYK}
\label{sec:conditions}
Yu \emph{et al.}~\cite{Yu2025SKQD} prove that SKQD converges in polynomial time if (a) the reference state has at least inverse-polynomial overlap with the ground state, (b) the spectral gap is large enough that a Krylov space of modest dimension resolves the ground state, and (c) the ground state is concentrated on polynomially many computational-basis states. Conditions (a) and (b) are those of KQD. Condition (c) is specific to sampling and is the one that fails generically for strongly correlated states: if the ground-state weight is spread over exponentially many configurations, the sampled subspace must itself be exponentially large~\cite{Reinholdt2025}. Conversely, a sparse ground state does not by itself make the problem easy classically: finding a small set of configurations that certifies a low energy is, in the worst case, as hard as any search problem that a quantum computer can solve and a classical one can verify~\cite{Rajakumar2026}. For SYK-type models with all-to-all random couplings one expects (c) to fail in a generic basis, so the useful question is not whether SKQD is efficient but \emph{how} its cost scales and what sets the scaling.

To make this precise we need a cost measure. Consider the normalized ground state expanded in the computational basis, $\ket{G}=\sum_xg_x\ket{x}$, and let $p_x=|g_x|^2$ be the weights of the ground state in the measurement basis. A selected-subspace method cannot do better than the \emph{oracle} subspace that keeps the configurations of largest weight. We therefore measure the classical cost by
\begin{equation}
K_\epsilon\equiv\min\Big\{|\cS|:\ \sum_{x\in\cS}p_x\ge1-\epsilon\Big\},
\label{eq:Keps}
\end{equation}
the smallest number of configurations required to capture a fraction $1-\epsilon$ of the ground-state probability, and define the \emph{cost exponent}
\begin{equation}
\kappa\equiv\lim_{N\to\infty}\frac{\ln K_\epsilon}{N\ln2},\qquad 0<\epsilon<1\ \text{fixed},
\label{eq:kappa}
\end{equation}
so that $\kappa=1$ corresponds to growth as fast as the full Hilbert space, whereas $\kappa <1$ signals an exponential reduction in the number of configurations required. Where the limit does not exist, the statements below hold for the limit superior and inferior separately. Since $K_\epsilon$ refers to the oracle, $\kappa$ is a property of the state and of the basis.

The oracle does not, however, determine the actual sampling cost of SKQD. Sampling from the Krylov states can introduce an additional overhead because the configurations they populate need not coincide with those carrying the largest weight in the ground state. The two exponents coincide only if the overhead of Krylov sampling is subexponential in $N$, a condition that we test numerically in \cref{sec:emul}, but do not prove. Throughout the paper, $K_\epsilon$ with a subscript denotes a subspace size, and $d$ denotes the Krylov dimension.

A closely related quantity is the Shannon entropy of the ground-state probability distribution, also known as the participation entropy,
\begin{equation}
S_1=-\sum_x p_x\ln p_x ,
\label{eq:S1}
\end{equation}
studied extensively in many-body physics~\cite{Stephan2009,Luitz2014}. It is a convenient proxy for $\ln K_\epsilon$, but not a substitute. Only a one-sided relation holds in general. Markov's inequality applied to the non-negative variable $-\ln p_x$, whose mean is $S_1$, shows that the configurations with $-\ln p_x<S_1/\epsilon$ carry a weight of at least $1-\epsilon$. There are fewer than $e^{S_1/\epsilon}$ of them, hence
\begin{equation}
\ln K_\epsilon\le\frac{S_1}{\epsilon}.
\label{eq:markov}
\end{equation}

There is no general lower bound of this type, and at finite $N$ the difference $\ln K_\epsilon-S_1$ can be large, as we will see in \cref{sec:sparsity}. Only when $-\ln p_x$ concentrates around its mean, with fluctuations of order $\sqrt N$, do the two quantities share the same exponent, $\ln K_\epsilon=S_1+O(\sqrt N)$. The oracle bounds every selected-subspace method, classical ones included, so by itself it says nothing about a quantum advantage: classical selected configuration interaction~\cite{Huron1973,HolmesTubmanUmrigar2016} chooses configurations by perturbative estimates of their amplitudes and can approach the oracle as well. We compare the two in \cref{sec:emul}.

%%%%%%%%%%%%%%%
%
%%%%%%%%%%%%%%%
\section{The size basis}
\label{sec:sizebasis}

The oracle cost introduced in the previous section depends on the measurement basis, which is determined by how the fermionic degrees of freedom are encoded into qubits. For the MQ model, pairing Majorana fermions across the two sides provides a particularly natural choice. In this basis, computational-basis states correspond to Majorana strings of definite operator size. As we show below, this identification gives a direct physical interpretation to the configurations sampled by SKQD and makes several useful properties of the model, including its $\mathbb Z_4$ symmetry and the entanglement structure of sampled states, particularly transparent.

\subsection{Maldacena--Qi fermions as qubits}
The natural encoding of the MQ model pairs the Majorana fermions on opposite sides into complex fermions,
\begin{equation}
c_j=\frac{\psi_L^j+i\psi_R^j}{\sqrt2},\qquad n_j=c_j^\dagger c_j=\tfrac12+i\psi_L^j\psi_R^j .
\label{eq:cj}
\end{equation}
By construction, the infinite-temperature TFD $\ket{I}$ is the vacuum of all $c_j$, while the interaction between the two sides becomes
\begin{equation}
H_{\rm int}=\mu\sum_{j=1}^N\Big(n_j-\tfrac12\Big).
\label{eq:Hint}
\end{equation}
We map each $c_j$ to qubit $j$ by a Jordan--Wigner transformation on the interleaved Majoranas, $\gamma_{2j}=\sqrt2\,\psi_L^j=Z_{<j}X_j$ and $\gamma_{2j+1}=\sqrt2\,\psi_R^j=Z_{<j}Y_j$, where $Z_{<j}=\prod_{k<j}Z_k$. The infinite-temperature TFD is therefore simply the qubit vacuum, $\Iket=\ket{0\cdots0}$, $H_{\rm int}=-\frac{\mu}{2}\sum_jZ_j$ is diagonal, and the model uses $N$ qubits, as in any encoding that does not use symmetries to remove qubits.

The Krylov reference state of SKQD is therefore prepared without any gates, and the only nontrivial part of the circuit is the evolution under $H_L+H_R$. The same complex fermions were used as a basis for exact diagonalization of the coupled model in Ref.~\cite{AletHanadaJevickiPeng2021}. What is new here is their use as the measurement basis of a sampling algorithm and their reading in terms of operator size.

\subsection{Computational states are Majorana strings}
\label{sec:strings}
The physical interpretation of the computational basis
follows directly from the fact that $c_j\Iket=0$. Using \cref{eq:cj} one has $c_j^\dagger\Iket=\sqrt2\,\psi_L^j\Iket$, and therefore every computational-basis state is a Majorana string acting on one side:
\begin{equation}
\ket{x}=\Gamma_x\otimes\one\,\Iket,\qquad \Gamma_x=\prod_{j\in x}\sqrt2\,\psi_L^j,
\label{eq:strings}
\end{equation}
where $x\subseteq\{1,\dots,N\}$ is read as a bitstring and the product is ordered by increasing $j$. 

The strings $\Gamma_x$ form an orthonormal basis of operators on the left Hilbert space, $D^{-1}\tr(\Gamma_x^\dagger\Gamma_y)=\delta_{xy}$, where $D=2^{N/2}$ is the Hilbert-space dimension of one SYK cluster. Thus, any state can be written as $\ket\psi=(A\otimes\one)\Iket$ with $A=\sum_x\psi_x\Gamma_x$, and the Born probabilities of a computational-basis measurement are
\begin{equation}
p_x=|\psi_x|^2=\big|D^{-1}\tr(\Gamma_x^\dagger A)\big|^2 .
\label{eq:born}
\end{equation}
The Hamming weight $|x|$ is the \emph{size} of the string, and the total occupation
\begin{equation}
\cN=\sum_jn_j=\frac N2+\sum_j i\psi_L^j\psi_R^j
\label{eq:size}
\end{equation}
is the size operator of the operator-growth literature~\cite{RobertsStanfordStreicher2018,QiStreicher2019,Brown2023,Nezami2023, LinMaldacenaZhao2019}. The MQ coupling is $\mu(\cN-N/2)$. A computational-basis measurement of the MQ qubits thus samples the full Majorana-string decomposition of $A$, of which the size distribution $p_n=\sum_{|x|=n}p_x$ is a coarse-graining. The strings are operators on the left system only; the tensor notation refers to the left/right factorization of \cref{app:frames}. For the TFD, \cref{eq:tfd} gives $A\propto e^{-\beta H_L/2}\propto\rho_\beta^{1/2}$, where $\rho_\beta$ is the thermal density matrix of one SYK model. The sparsity of the MQ ground state in the computational basis is therefore the Majorana-string sparsity of $\sqrt{\rho_{\beff}}$, and the bitstrings that SKQD samples are draws from a size distribution. Spectral signatures of operator size in the coupled model have recently been analyzed in Ref.~\cite{SantosSuarez2026}.

\subsection{The $\mathbb Z_4$ symmetry as error detection}
\label{sec:z4}
Inverting \cref{eq:cj}, $\psi_L^j=(c_j+c_j^\dagger)/\sqrt2$ and $\psi_R^j=-i(c_j-c_j^\dagger)/\sqrt2$. A quartic term of $H_L$ is $\frac14\prod_m(c_m+c_m^\dagger)$ over its four indices, and the same term of $H_R$ is $\frac14\prod_m(c_m-c_m^\dagger)$. Expanding both products, each term with $r$ creation operators appears in the sum with weight $1+(-1)^r$. Only $r=0,2,4$ survive and $H_L+H_R$ changes $\cN$ by $0$ or $\pm4$. In the qubit representation,
\begin{equation}
H_L+H_R=\sum_{i<j<k<l}\frac{J_{ijkl}}{2}\,P^{ijkl}_X\,\frac{1+Z_iZ_jZ_kZ_l}{2},
\label{eq:z4}
\end{equation}
where $P_X^{ijkl}$ is the Pauli string of $\gamma_{2i}\gamma_{2j}\gamma_{2k}\gamma_{2l}$. The projector lets a term flip four qubits only when they hold an even number of excitations. Hence $Q=\cN\bmod4$ is conserved. This $\mathbb Z_4$ symmetry of the MQ model is known~\cite{GarciaGarcia2019,PluggeLantagneFranz2020,AletHanadaJevickiPeng2021} and relies on $J^R=J^L$. Its role here is different: in the size basis it is \emph{diagonal}. The reference state has $Q=0$, and in all our samples the ground state lies in the $Q=0$ sector, as also found in Refs.~\cite{AletHanadaJevickiPeng2021,SantosSuarez2026}, whose dimension is
\begin{equation}
\dsec=\#\{x:|x|\equiv0\ (\mathrm{mod}\ 4)\}=2^{N-2}+2^{N/2-1}\cos\frac{\pi N}{4}.
\label{eq:dz4}
\end{equation}
We checked this separately by diagonalizing the $Q=2$ sector (\cref{tab:gap} in \cref{app:frames}). The gap $E_0(Q{=}2)-E_0(Q{=}0)$ is positive in every realization for $\mu/J=0.01$--$0.64$ at $N=8$, $12$, and $16$. It is smallest at $N=12\equiv4\pmod8$, where it drops to $0.002$ at $\mu=0.01$, reflecting the degeneracies of the decoupled SYK spectrum in this symmetry class~\cite{YouLudwigXu2017,Cotler2017}. Any sampled bitstring with $|x|\not\equiv0\pmod4$ is therefore a detected error. Odd sizes violate fermion parity; sizes $\equiv2$ violate the $\mathbb Z_4$ charge. A uniformly random bitstring passes this test with probability $\dsec/2^N\to1/4$. The $\mathbb Z_4$ check plays the role that particle-number and spin conservation play in configuration recovery for chemistry~\cite{RobledoMoreno2025}, and that lattice symmetries play in symmetry-adapted SQD~\cite{Nogaki2025}.

\subsection{Entanglement from a sampled vector}
\label{sec:entsample}
The left--right entanglement of any vector supported on sampled configurations follows from \cref{eq:strings}. For $\ket\psi=(A\otimes\one)\Iket$, tracing out $R$ in the fermionic tensor factorization gives
\begin{equation}
\rho_L=\frac{AA^\dagger}{D},\qquad A=\sum_{x\in\cS}\psi_x\Gamma_x ,
\label{eq:rhoL}
\end{equation}
because $\Iket$ is maximally entangled. The von Neumann entropy can be computed exactly by mapping the vector to the left/right tensor-product frame with a fermionic Gaussian unitary (\cref{app:frames}); this requires the $D\times D$ matrix $A$, which has as many entries as the full state vector, so it is limited to sizes at which the state itself can be stored. The R\'enyi-2 entropy needs only products of sampled strings: writing $\Gamma_x\Gamma_y^\dagger=\eta_{xy}\Gamma_{x\oplus y}$ with $\eta_{xy}\in\{\pm1\}$ (the strings are products of Hermitian Majoranas that square to one, and $\Gamma_y^\dagger=(-1)^{|y|(|y|-1)/2}\Gamma_y$),
\begin{equation}
e^{-S_2}=\tr\rho_L^2=\frac1D\sum_u|C_u|^2,\quad
C_u=\sum_{x\in\cS}\psi_x\psi^*_{x\oplus u}\,\eta_{x,x\oplus u},
\label{eq:renyi2}
\end{equation}
which costs $O(|\cS|^2)$ operations and never forms a $2^N$-dimensional vector; it also needs memory for up to $|\cS|^2$ distinct coefficients $C_u$, which limits it to $|\cS|\lesssim10^5$--$10^6$. \Cref{eq:rhoL} also explains a feature that matters for SKQD: a single configuration $\ket x$ has $\rho_L=\one/D$, because $\Gamma_x$ is unitary, and is \emph{maximally} entangled. Truncating a state to a few sampled configurations therefore tends to \emph{increase} its left--right entanglement, in contrast with the Schmidt-rank intuition $S\le\ln|\cS|$ that applies to bases aligned with the bipartition. The statement can be made precise.

\begin{lemma}[entanglement of truncated vectors]
\label{lem:ent}
Let $\ket\psi$ be normalized and supported on a set $\cS$ of computational-basis configurations. Then
\[
S_{\rm vN}(\rho_L)\;\ge\;S_2(\rho_L)\;\ge\;S_\infty(\rho_L)\;\ge\;\ln D-\ln|\cS| .
\]
\end{lemma}
\noindent\emph{Proof.} Each $\Gamma_x$ is unitary, so $\|A\|\le\sum_{x\in\cS}|\psi_x|\le|\cS|^{1/2}$ and the largest eigenvalue of $\rho_L=AA^\dagger/D$ is at most $|\cS|/D$. $\square$

\Cref{lem:ent} is the size-basis counterpart of $S\le\ln|\cS|$. It guarantees an upward bias whenever $|\cS|<De^{-S_L(G)}$; beyond that, the bias is an empirical finding, which we quantify in \cref{sec:entbias}.

\subsection{Energy conservation bounds the size of exact Krylov states}
\label{sec:krylovbound}
The Krylov states of SKQD are constrained by a simple exact identity. The SYK Hamiltonians are traceless, so $\bra IH\Iket=-\mu N/2$, and energy conservation gives, for $\ket{\psi(t)}=e^{-iHt}\Iket$,
\begin{equation}
\mu\,\langle\cN\rangle_t=-\langle H_L+H_R\rangle_t\le2|\Esyk| ,
\label{eq:krylovbound}
\end{equation}
where $\Esyk$ is the ground-state energy of one SYK model, minimized over both parity sectors. The mean size fraction of every Krylov state, at every time, is thus bounded by $f_K\le2|\varepsilon_0|/\mu$ with $\varepsilon_0=\Esyk/N$. At large $N$, $\varepsilon_0\to-0.0406$~\cite{MaldacenaStanford2016}, so for $\mu>\mu_*\equiv4|\varepsilon_0|\approx0.16$ the mean size of every Krylov state stays below the typical size $N/2$ of a random bitstring (at $N\le24$, $|\varepsilon_0|\simeq0.049$ and $\mu_*\simeq0.2$). Together with the $\mathbb Z_4$ check, this separates signal from depolarizing noise by size alone (\cref{sec:noise}). The bound also shows that Krylov states are ``hotter'' than the ground state: they carry the energy density $-\mu/2$ of $\Iket$, which lies above the ground-state energy density by an $O(1)$ amount, and at late times they sample configurations typical of that energy rather than of the ground state. The bound relies on exact energy conservation. Trotterized evolution conserves only a Floquet quasienergy, so for the circuits of \cref{sec:resources} it holds up to the Trotter error.

%%%%%%%%%%%%%%%
%
%%%%%%%%%%%%%%%
\section{Sampling cost from operator size}
\label{sec:cost}

\subsection{A bound on the participation entropy}

Group the configurations by size. Writing $p_x=p_n\,p_{x|n}$ for $|x|=n$, the chain rule of the Shannon entropy and the fact that there are $\binom Nn$ strings of size $n$ give

\begin{equation}
\begin{split}
S_1&=H(\{p_n\})+\sum_np_n\,S_1(\{p_{x|n}\})\\
&\le H(\{p_n\})+\sum_np_n\ln\binom Nn\equiv B ,
\end{split}
\label{eq:Bdef}
\end{equation}
where $H(\{p_n\})=-\sum_np_n\ln p_n$. The bound $B$ is saturated when all strings of a given size carry equal weight. Using $\ln\binom Nn\le Nh(n/N)$ with the binary entropy $h(f)=-f\ln f-(1-f)\ln(1-f)$, the concavity of $h$, and $H(\{p_n\})\le\ln(N/4+1)$ in the $Q=0$ sector, we obtain a first statement.

\begin{lemma}[participation entropy]
\label{thm:bound}
Let $\ket\psi$ lie in the $Q=0$ sector and have mean size fraction $f=\langle\cN\rangle/N$. Then
\begin{equation}
S_1(\psi)\;\le\;B\;\le\;N\,h(f)+\ln\!\Big(\frac N4+1\Big).
\label{eq:bound}
\end{equation}
\end{lemma}
\noindent This is the standard typical-set argument of information theory~\cite{CoverThomas2006}; the proof is in \cref{app:proofs}. It needs no assumption about the shape of the size distribution. The two inequalities are of different quality. The first is saturated up to a constant when the amplitudes within each shell are random, which we find for dense couplings in \cref{sec:pt}. The second is saturated only to leading order in $N$, and only if the size fluctuations are at most extensive, $\Var(\cN)=O(N)$, because the gap left by the concavity step is

\begin{equation}
N\Big[h(f)-\sum_np_n\,h(n/N)\Big]\simeq\frac{\Var(\cN)}{2Nf(1-f)} ,
\label{eq:jensen}
\end{equation}
which is $O(1)$ if $\Var(\cN)=O(N)$. In that case the $\frac12\ln N$ terms of $H(\{p_n\})$ and of $\ln\binom Nn$ cancel, and $B=Nh(f)-O(1)$ with a constant that depends on $\Var(\cN)/N$ and $f$.
The lemma bounds $S_1$, which is only a proxy for the cost. The same counting bounds the oracle subspace directly.

\begin{proposition}[oracle subspace]
\label{prop:oracle}
Let $\ket\psi$ lie in the $Q=0$ sector, and let $n_\epsilon$ be the smallest size such that $\sum_{n\le n_\epsilon}p_n\ge1-\epsilon$. If $n_\epsilon\le N/2$, then

\begin{equation}
K_\epsilon\;\le\sum_{\substack{n\le n_\epsilon\\ n\equiv0\,(4)}}\binom Nn\;\le\;e^{Nh(n_\epsilon/N)} .
\label{eq:Kbound}
\end{equation}
If moreover $f<\frac12$ and $\Var(\cN)\le vN$, and $N\ge v/[\epsilon(\frac12-f)^2]$ so that $n_\epsilon\le N/2$, then

\begin{equation}
\ln K_\epsilon\;\le\;Nh(f)+h'(f)\sqrt{vN/\epsilon},
\label{eq:Kbound2}
\end{equation}
where $h'(f)=\ln[(1-f)/f]$.
\end{proposition}
\noindent\emph{Proof.} All strings with $|x|\le n_\epsilon$ together carry a weight of at least $1-\epsilon$, so the oracle needs no more configurations than there are such strings. The second inequality in \cref{eq:Kbound} is the standard bound $\sum_{k\le\alpha N}\binom Nk\le e^{Nh(\alpha)}$ for $\alpha\le\frac12$. For \cref{eq:Kbound2}, Cantelli's inequality gives $P(\cN-\langle\cN\rangle\ge t)\le\Var(\cN)/[\Var(\cN)+t^2]<\epsilon$ for $t=\sqrt{\Var(\cN)/\epsilon}$. Hence the allowed sizes below $fN+t$ carry weight above $1-\epsilon$, and $n_\epsilon<fN+\sqrt{vN/\epsilon}$. Concavity of $h$ then gives $h(n_\epsilon/N)\le h(f)+h'(f)(n_\epsilon/N-f)$, and $h'(f)>0$ for $f<\frac12$. $\square$

\begin{corollary}[cost exponent]
\label{cor:kappa}
If $\Var(\cN)=O(N)$ and $f\to f_\infty<\frac12$ as $N\to\infty$, then $\kappa\le h(f_\infty)/\ln2$. If in addition the normalized weights $y_x=\binom Nn\,p_x/p_n$ within the shells $|n-fN|=O(\sqrt N)$ have a bounded second moment,
\[
M_2(n)\equiv\binom Nn^{-1}\sum_{|x|=n}y_x^2\;\le\;\bar M_2\qquad\text{uniformly in }N,
\]
then $\kappa=h(f_\infty)/\ln2$.
\end{corollary}
\noindent The upper bound is immediate from \cref{eq:Kbound2}. The lower bound uses the fact that a fraction $\delta$ of the configurations of a shell carries at most a fraction $(\delta M_2)^{1/2}$ of its weight; the proof is in \cref{app:proofs}. $M_2$ is the kurtosis of the amplitudes within a shell. It equals $3$ for the Porter--Thomas law, and \cref{fig:size}(b) gives $3.01$--$3.16$. Both bounds concern the oracle subspace and hold for every fixed $0<\epsilon<1$. Together, these statements turn the question ``how sparse is the ground state?'' into the question ``how large is its typical operator?''.

\subsection{The size fraction is a two-sided correlator}
\label{sec:corr}

By \cref{eq:cj}, the size fraction of \emph{any} state is
\begin{equation}
f=\frac{\langle\cN\rangle}N=\frac12+\frac1N\sum_j\langle i\psi_L^j\psi_R^j\rangle ,
\label{eq:fcorr}
\end{equation}
one half plus the equal-time two-sided correlator. For the ground state it follows from the energy alone. By the Hellmann--Feynman theorem applied to \cref{eq:Hint},
\begin{equation}
f=\frac12+\frac1N\frac{\partial E_0}{\partial\mu} .
\label{eq:HF}
\end{equation}
For a thermofield double, the correlator is the thermal two-point function at half the thermal circle.
\begin{remark}[TFD]
For $\ket{\TFD_\beta}$ of \cref{eq:tfd},
\begin{gather}
f_\TFD(\beta)=\frac12-G_\beta(\beta/2),\label{eq:fTFD}\\
G_\beta(\tau)=\frac{\tr\big[e^{-(\beta-\tau)H_L}\psi^je^{-\tau H_L}\psi^j\big]}{Z(\beta)} ,\nonumber
\end{gather}
averaged over $j$. Indeed, $\psi_R^j\Iket=i\psi_L^j\Iket$ and $\psi_R^j$ commutes with $H_L$, so $\bra{\TFD_\beta}i\psi_L^j\psi_R^j\ket{\TFD_\beta}=-(D/Z)\bra I e^{-\beta H_L/2}\psi_L^j e^{-\beta H_L/2}\psi_L^j\Iket=-G_\beta(\beta/2)$, using $\bra IX_L\Iket=D^{-1}\tr X_L$. This is the familiar statement that the size of $\rho_\beta^{1/2}$ is set by the half-period correlator~\cite{QiStreicher2019,LinMaldacenaZhao2019,RobertsStanfordStreicher2018}.
\end{remark}
\Cref{prop:oracle,eq:fcorr,eq:HF} together give the central statement of this paper: \emph{the classical cost of selecting the MQ ground state in the computational basis is controlled by the equal-time two-sided correlator.} In the semiclassical regime this is the correlator that measures the length of the wormhole, \cref{eq:geodesic}. The two limits are simple. At $\beta\to0$, $G_\beta(\beta/2)=1/2$, $f=0$, and $\Iket$ is a single configuration. As $\beta\to\infty$ at large $N$, $G_\beta(\beta/2)\to0$, $f\to1/2$, and the bound approaches the size of the full Hilbert space.

\subsection{Large $N$, conformal limit, and the bulk}
\label{sec:largeN}
At large $N$, the ground-state value of $\langle i\psi_L\psi_R\rangle$, and hence $f$, follows from the Schwinger--Dyson (SD) equations of the coupled model at low temperature, which we solve numerically in \cref{app:SD}. Two limits are instructive. In the conformal regime $1\ll\beta J\ll N$, the TFD correlator is $G_\beta(\beta/2)=b(\pi/\beta J)^{2\Delta}$ with $b^q\pi=(\frac12-\Delta)\tan\pi\Delta$ \cite{MaldacenaStanford2016}. Expanding $h(f)=\ln2-2(\frac12-f)^2+O((\frac12-f)^4)$, the bound on the cost exponent of a TFD becomes, for $q=4$,
\begin{equation}
\begin{split}
\kappa_\TFD\;\le\;\frac{h(f_\TFD)}{\ln2}&\simeq1-\frac{2b^2\pi}{\ln2}\,\frac1{\beta J}\\
&=1-\frac{\sqrt\pi}{\ln2}\,\frac1{\beta J}\approx1-\frac{2.56}{\beta J}.
\end{split}
\label{eq:kappaconf}
\end{equation}
This form requires $\beta J\gtrsim10$. At $\beta J=10$ it gives $0.744$, against $h(f_\TFD)/\ln2=0.727$ from the same conformal correlator, and for $\beta J<3.5$ the conformal value of $G_\beta(\beta/2)$ exceeds $\frac12$.
For the MQ ground state at small $\mu$, the equal-time left--right correlator scales as $\frac12-f\propto\mu^{2\Delta/(2-2\Delta)}=\mu^{1/3}$~\cite{MaldacenaQi2018}, so that the guaranteed saving shrinks as $1-h(f)/\ln2\simeq c\,\mu^{2/3}$, with a constant $c$ that we extract from the SD solution.

In the bulk, \cref{eq:geodesic} identifies $\frac12-f=|\langle i\psi_L\psi_R\rangle|\propto e^{-\Delta\tilde\ell}$. The saving that \cref{thm:bound} guarantees relative to the full Hilbert space is therefore
\begin{equation}
1-\frac{h(f)}{\ln2}\simeq\frac{2}{\ln2}\,\big|\langle i\psi_L\psi_R\rangle\big|^2\propto e^{-2\Delta\tilde\ell} :
\label{eq:length}
\end{equation}
\emph{the guaranteed sparsity of the ground state disappears exponentially with the length of the wormhole}. In the semiclassical regime of a long throat, which is where the gravitational description is cleanest, the bound no longer separates SKQD from exhaustive diagonalization. Conversely, short wormholes ($\beff J$ of order a few) are exponentially sparse in the size basis. Both \cref{eq:length} and its bulk reading are asymptotic statements: the expansion of $h$ requires $\frac12-f\ll\frac12$, and the geometric meaning of $\tilde\ell$ requires a long throat. At $\mu=0.32$, for instance, $\frac12-f_\infty=0.43$.

The disappearance of sparsity is a property of the size basis. In any basis of product form with respect to the left--right factorization, the participation entropy is at least $S_L$, with equality in the Schmidt basis, whose support never exceeds $D=2^{N/2}$ configurations ($\kappa\le\frac12$). The size basis is not of this form, since each of its states is maximally entangled. It beats every product basis when $S_1<S_L$, at leading order when $Nh(f)<S_L$, and necessarily loses once $h(f)/\ln2>\frac12$, that is, for $f>0.110$. At large $N$ the crossover lies between $\mu=0.32$ and $0.16$ ($\kappa_\infty=0.35$ and $0.53$). For a low-temperature TFD the Schmidt-basis exponent tends to $s_0/\ln2\approx0.34$, whereas the size-basis exponent tends to one. The Schmidt basis is not accessible to SKQD, since measuring in it requires diagonalizing $H_L$; the comparison shows that the size basis is natural for short wormholes only. The crossover condition $h\big(\frac12-G_\beta(\beta/2)\big)=\Sth(\beta)/N$ defines the temperature below which the size basis loses.

%%%%%%%%%%%%%%%
%
%%%%%%%%%%%%%%%
\section{Numerical results}
\label{sec:results}

\subsection{Methods}
We computed the $Q=0$ ground state of \cref{eq:H} by exact diagonalization for $N=8$ to $24$, i.e., up to $\dsec=4.2\times10^6$ configurations, using a block-dense representation in the left/right frame and a fermionic Gaussian map to the size basis (\cref{app:frames}). The numbers of disorder realizations are $40,30,16,8,6,4,2,2,1$ for $N=8,10,\dots,24$, and the couplings range over $\mu/J\in[0.01,1.28]$ ($[0.02,1.28]$ for $N\ge20$). The spread between realizations decreases with $N$. At $\mu=0.32$ the relative standard deviation of $S_1/N$ is $8\%$, $3.5\%$, and $1.3\%$ at $N=12$, $16$, and $20$, that of $f$ is $10\%$, $4\%$, and $1.6\%$, and the standard deviation of $\ln K_{0.99}$ stays below $0.1$ for all $N\ge12$ and $\mu\ge0.08$. For each state we record the energy and gap, the best TFD fidelity $\max_\beta|\braket{\TFD_\beta}{G}|^2$ (which defines $\beff$), the entanglement entropy $S_L$, the size distribution $p_n$, the participation entropy $S_1$, and the numbers of configurations $K_\epsilon$ that carry a fraction $1-\epsilon$ of the weight, in both the size basis and the left/right basis. Large-$N$ results come from the Schwinger--Dyson equations at $\beta J=200$ and $500$ (\cref{app:SD}). Figures show averages over realizations,
with the spread between realizations quoted above; at $N=24$ a single realization is shown.

\subsection{The ground state is close to a TFD}
\label{sec:baseline}

\begin{figure*}[t]
\centering
\includegraphics[width=\textwidth]{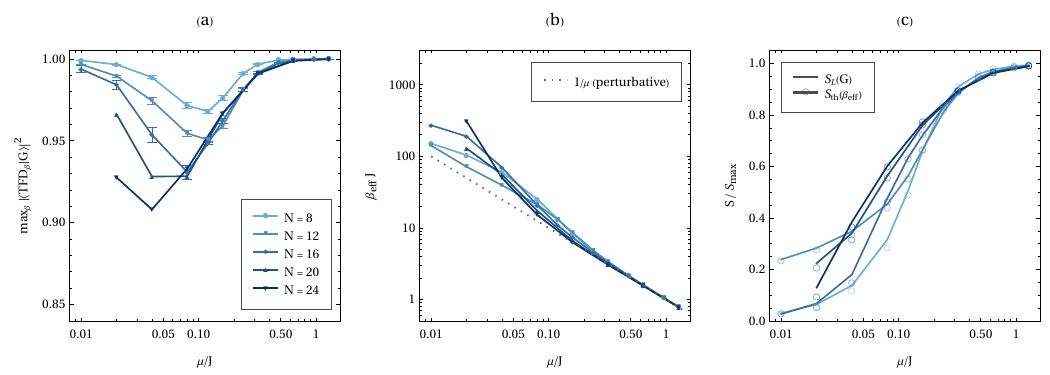}
\caption{Ground state versus TFD. (a) Best TFD fidelity; error bars are standard errors over realizations. (b) Effective inverse temperature from the fidelity maximum (symbols), compared with the perturbative result $\beff=1/\mu$ (dotted). (c) Left--right entanglement of the ground state (lines) and thermal entropy at $\beff$ (open circles), in units of $S_{\max}=\frac N2\ln2$.}
\label{fig:baseline}
\end{figure*}

\Cref{fig:baseline} establishes the physical baseline. The ground state overlaps a TFD with fidelity above $0.9$ over two decades of $\mu$. The minimum moves to smaller $\mu$ as $N$ grows, from $\mu\simeq0.12$ at $N\le12$ to $0.08$ at $N=14$--$18$ and $0.04$ at $N=20$--$24$ on our grid of couplings, and decreases slowly with $N$, as expected from an overlap exponent that is extensive but small~\cite{MaldacenaQi2018}. At large $\mu$, $\beff\mu\to1$, as first-order perturbation theory predicts. The entanglement entropy agrees with $\Sth(\beff)$ to within $0.3\%$ for $\mu\ge0.16$ and within $4\%$ at $\mu=0.08$ for $N\ge12$ ($0.8\%$ at $N=24$), confirming \cref{eq:SLSth} at finite $N$.

Panel (b) also shows the main finite-size effect. For $\mu\gtrsim0.3$, $\beff$ follows the perturbative $1/\mu$ and depends little on $N$. At smaller $\mu$ it grows rapidly and depends on $N$: at $\mu=0.08$, $\beff J\simeq15$--$21$ at $N=16$--$24$. The conformal window $1\ll\beta J\ll N$ does not exist at these sizes, and the low-energy specific heat $C\simeq0.39N/(\beta J)$ of each SYK copy (our SD value, consistent with $4\pi^2\sqrt2\,\alpha_S$ and the Schwarzian coefficient $\alpha_S\approx0.0071$ of Ref.~\cite{MaldacenaStanford2016}, defined with respect to $\mathcal J=J/\sqrt2$) is of order one or smaller once $\beta J\gtrsim0.4N$. In this regime the Schwarzian mode fluctuates strongly and the finite-$N$ ground state is closer to the product of the two decoupled SYK ground states than the large-$N$ saddle is. At $N=16$ its overlap with that product is $0.79$, $0.57$, $0.23$, and $0.08$ at $\mu=0.02$, $0.04$, $0.08$, and $0.16$ (six realizations), so the decoupled limit is approached only for $\mu\lesssim0.04$. We compare with large $N$ in \cref{sec:finiteN} through the size fraction, which, unlike $\beff$, is defined in the same way at finite and infinite $N$.

\subsection{Size distribution and Porter--Thomas shells}
\label{sec:pt}

\begin{figure*}[t]
\centering
\includegraphics[width=\textwidth]{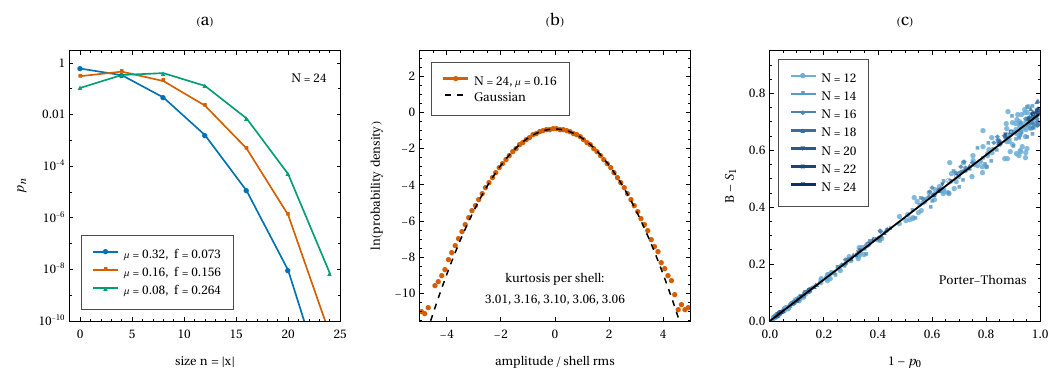}
\caption{Structure of the ground state in the size basis. (a) Size distribution $p_n$ for three couplings; only $n\equiv0\pmod4$ is populated. (b) Distribution of amplitudes within size shells, normalized by the shell rms, for $N=24$, $\mu=0.16$, compared with a Gaussian; the vertical axis is the natural logarithm of the probability density. The per-shell kurtosis is close to the Gaussian value $3$; it is the constant $M_2$ of \cref{cor:kappa}. (c) Deficit of the participation entropy below the random-string bound $B$ of \cref{eq:Bdef}, for all $N\ge12$ and $\mu$, versus the weight outside the reference configuration. The line is the Porter--Thomas prediction $(2-\gamma_E-\ln2)(1-p_0)$ with no free parameters.}
\label{fig:size}
\end{figure*}

\Cref{fig:size}(a) shows the size distribution. Only sizes $n\equiv0\pmod 4$ appear, as required by the $\mathbb Z_4$ symmetry. The reference configuration $n=0$ carries the weight $p_0=|\braket IG|^2$, which decays exponentially with $N$; at $N=24$, $-\ln p_0/N=0.0065$, $0.020$, $0.049$, and $0.092$ for $\mu=0.64$, $0.32$, $0.16$, and $0.08$. The shape of $p_n$ is that of a gas of hard-core quartets, in which a string of size $4m$ is a product of $m$ disjoint quartets: $p_{4m}\propto\binom N{4m}\frac{(4m)!}{(4!)^mm!}\big[\lambda/\binom N4\big]^m$, with $\lambda$ fixed by $f$. This is the leading cluster structure of $e^{-\beff H_L/2}\Iket$, and it gives $\Var(\cN)=4fN(1-f)/(1+3f)$, which reduces to the Poisson value $4fN$ only for $f\ll1$. At $N=16$ the exact ratios $\Var(\cN)/4fN=0.80$, $0.58$, and $0.41$ at $\mu=0.32$, $0.16$, and $0.08$ agree with the predicted $0.76$, $0.54$, and $0.37$ to within $5$--$12\%$, so the size fluctuations are extensive.

Within each shell of fixed size, the amplitudes are real and Gaussian distributed [\cref{fig:size}(b)]. This is natural for random couplings: in perturbation theory the size-four amplitudes are proportional to $J_{ijkl}$, higher shells are sums of many products of couplings, and all strings of a given size are statistically equivalent under the disorder average. The weights $p_x$ within a shell then follow the Porter--Thomas distribution~\cite{PorterThomas1956}, whose Shannon entropy falls short of the logarithm of the number of states by the universal constant $c_{\rm PT}=2-\gamma_E-\ln2\simeq0.730$ for real amplitudes. Applied shell by shell to \cref{eq:Bdef}, this gives
\begin{equation}
S_1=B-c_{\rm PT}\,(1-p_0)+o(1),
\label{eq:PT}
\end{equation}
since the reference configuration forms a shell with a single state. \Cref{fig:size}(c) tests \cref{eq:PT} without adjustable parameters. For $\mu>0.1$ the residual has rms $0.014$ at $N=12$ and below $0.006$ for $N\ge18$. Deviations larger than $0.1$ occur only for $N\le10$ at small $\mu$, where shells are small. Shell by shell, the entropy deficit at $N=16$ is $0.72$--$0.76$ for $n=4$, $8$, and $12$ and every $\mu$, against $c_{\rm PT}=0.730$.

\Cref{eq:PT} has a strong consequence. Because $B=Nh(f)+O(\ln N)$, the bound of \cref{thm:bound} is saturated to leading order, and the participation entropy, hence the cost exponent, is \emph{determined} by the size fraction:
\begin{equation}
\kappa_\infty=\frac{h(f_\infty)}{\ln2},
\label{eq:kappainf}
\end{equation}
where $f_\infty$ is the large-$N$ size fraction; \cref{cor:kappa} makes this rigorous for extensive size fluctuations and bounded shell kurtosis. The same Porter--Thomas shell model predicts the oracle subspace size. Keeping all configurations above a global weight threshold $t$, the captured weight and the number of configurations follow from the tail of the $\chi^2_1$ distribution in each shell. With the exact $p_n$ as the only input, this reproduces $K_{0.9}$, $K_{0.99}$, and $K_{0.999}$ with median ratios $1.00$--$1.01$; $90\%$ of all cases lie within $\pm6\%$, and the largest deviation is $24\%$ ($N\ge12$, $\mu\ge0.04$; dashed lines in \cref{fig:cost}(b)).

\subsection{Sparsity and the cost law at finite and infinite $N$}
\label{sec:sparsity}

\begin{figure*}[t]
\centering
\includegraphics[width=\textwidth]{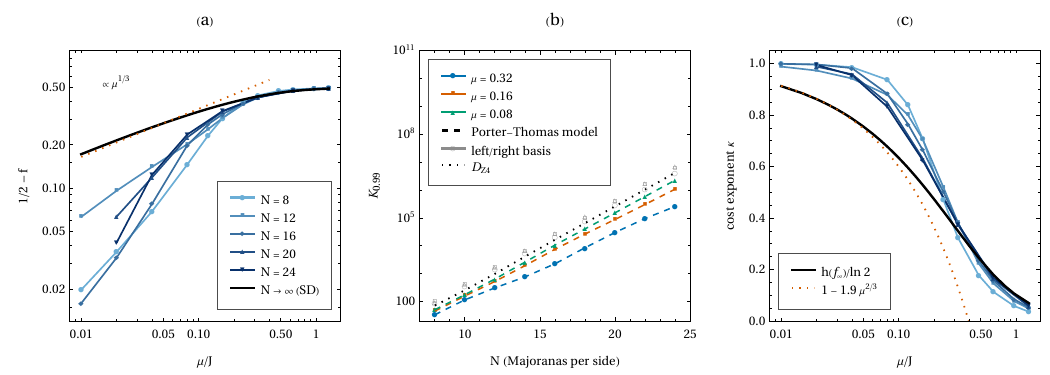}
\caption{Sampling cost. (a) Equal-time two-sided correlator $\frac12-f=|\langle i\psi_L\psi_R\rangle|$ of the ground state at finite $N$ (symbols) and from the large-$N$ SD equations (solid). The dotted line indicates $\mu^{1/3}$. (b) Number of configurations carrying $99\%$ of the weight in the size basis (filled symbols), the Porter--Thomas shell model evaluated on the exact $p_n$ (dashed lines), the left/right basis (open gray symbols), and the $\mathbb Z_4$-sector dimension (dots). (c) Cost exponent predicted by \cref{eq:kappainf} from the SD size fraction (solid) and $h(f_N)/\ln2$ at finite $N$ (symbols). The dotted line is the small-$\mu$ form $1-c\,\mu^{2/3}$, with $c=1.9$ fitted as $\mu\to0$.
}
\label{fig:cost}
\end{figure*}

The size basis is exponentially sparser than the left/right basis [\cref{fig:cost}(b)]. At $N=24$ the ratio of $K_{0.99}$ in the two bases is $250$, $16$, and $5.7$ for $\mu=0.64$, $0.32$, and $0.16$, and it grows with $N$. The left/right basis even exceeds $\dsec$, because the $\mathbb Z_4$ symmetry is not diagonal there. The reason is structural: the MQ pairs absorb the left--right entanglement, so the maximally entangled $\Iket$ is a single configuration. In the size basis, $K_{0.99}$ grows exponentially with $N$ at a $\mu$-dependent rate, below that of $\dsec$ for $\mu\gtrsim0.16$. At $N=4$ the ground state is known in closed form and shows the loss of sparsity at small $\mu$ explicitly (\cref{app:N4}). The left/right basis used here is the computational basis of the left/right frame, not the best product basis. The best product basis is the Schmidt basis, whose participation entropy is $S_L$. \Cref{tab:classical} compares the two: at $\mu=0.32$ the size basis is sparser ($S_1<S_L$), while for dense couplings at $\mu\le0.16$ it is less sparse ($S_1>S_L$) for every $N$ we tested, consistent with the crossover of \cref{sec:largeN}.

At the accessible sizes, however, $K_{0.99}$ grows faster than $e^{S_1}$. At $\mu=0.32$, for example, $\ln K_{0.99}-S_1$ increases from $5.1$ at $N=16$ to $8.1$ at $N=24$. The origin is a shell effect. When $fN$ is of order one, most of the weight sits in the shells $n=0$ and $4$, and the last percent lies in the shells $n=8$ and $12$, whose multiplicities $\binom Nn$ grow rapidly with $N$. The Porter--Thomas model captures this quantitatively, because it uses the exact $p_n$. Only when $fN\gg1$ does the size distribution concentrate, so that $\ln K_\epsilon=S_1+O(\sqrt N)$ and the growth rate approaches $\kappa_\infty$. The correction is $O(\sqrt N)$, not $O(1)$: in the hard-core-quartet model of \cref{sec:pt} combined with Porter--Thomas shells, $\ln K_{0.99}-S_1$ continues to grow at $\mu=0.32$, to $9.4$--$9.8$ at $N=32$ and $11.9$--$12.1$ at $N=40$. Between $N=20$ and $24$ the local growth exponent $\Delta\log_2K_{0.99}/\Delta N$ is $0.78$, $0.90$, and $0.97$ for $\mu=0.32$, $0.16$, and $0.08$, which is $2.2$, $1.7$, and $1.4$ times $\kappa_\infty$.

\label{sec:finiteN}
The asymptotic rate follows from \cref{eq:kappainf} and the large-$N$ size fraction [\cref{fig:cost}(a,c)]. The SD solution gives $f_\infty=0.066$, $0.120$, and $0.179$ for $\mu=0.32$, $0.16$, and $0.08$. The corresponding asymptotic cost exponents are
\begin{equation}
\kappa_\infty=0.35,\quad0.53,\quad0.68 ,
\end{equation}
and at small coupling $\frac12-f_\infty\propto\mu^{1/3}$, so that $\kappa_\infty\simeq1-1.9\,\mu^{2/3}$. This is a $\mu\to0$ asymptote: at $\mu=0.32$, $0.16$, and $0.08$ it gives $0.11$, $0.44$, and $0.65$. At $\mu\ge0.3$, finite-$N$ data agree with the large-$N$ values. At smaller $\mu$, the finite-$N$ ground states have \emph{larger} operator size than the large-$N$ saddle; for example, at $\mu=0.08$ the size fraction decreases only slowly, from $0.30$ at $N=16$ to $0.26$ at $N=24$, while $f_\infty=0.18$. This is the same finite-size effect as the large $\beff$ of \cref{fig:baseline}(b). In the strongly fluctuating Schwarzian regime the coupled ground state is closer to the product of the two decoupled ground states, whose size fraction is near $\frac12$. Consequently, at small $\mu$ the size fraction measured at $N\le24$ \emph{overestimates} its asymptotic value: at $N=24$ it is $0.156$ at $\mu=0.16$ and $0.264$ at $\mu=0.08$, against $f_\infty=0.120$ and $0.179$. We expect convergence only for $N\gg\beta J/0.4\simeq11$ and $18$, where $\beta$ is the inverse temperature at which the large-$N$ TFD has size fraction $f_\infty$ ($\beta J\simeq4.4$ and $7.1$). The participation entropy itself is better behaved. Its finite-difference growth rate $\kappa_N=[S_1(N)-S_1(N-4)]/(4\ln2)$ between $N=12$ and $24$ is $0.28$--$0.34$ at $\mu=0.32$ and $0.46$--$0.56$ at $\mu=0.16$, already consistent with $\kappa_\infty=0.35$ and $0.53$. At $\mu=0.08$ it is $0.68$--$0.82$, versus $\kappa_\infty=0.68$. Since $N$ and $N-4$ belong to different symmetry classes of the SYK model ($N\bmod8$)~\cite{YouLudwigXu2017,Cotler2017}, this estimate mixes classes; with two or three sizes per class we cannot resolve its class dependence.

\subsection{Sparse couplings}
\label{sec:sparse}

\begin{table*}[t]

\caption{Oracle subspace size $K_{0.99}$ (geometric mean over disorder realizations) for dense couplings and for sparse couplings with $kN$ quartets (realizations: dense as in \cref{sec:results}, i.e., $6,4,2,2,1$ for $N=16,\dots,24$; sparse $4$ for $N=12$ and $3$ for $N=14$--$24$). The size fraction $f$ agrees between dense and sparse models to within a few percent at each $(N,\mu)$.}
\label{tab:sparse}
\begin{ruledtabular}
\begin{tabular}{r rrr rrr rrr}
 & \multicolumn{3}{c}{$\mu=0.32$} & \multicolumn{3}{c}{$\mu=0.16$} & \multicolumn{3}{c}{$\mu=0.08$}\\
$N$ & dense & $k=8$ & $k=4$ & dense & $k=8$ & $k=4$ & dense & $k=8$ & $k=4$\\
\hline
12 & 313 & 148 & 90 & 521 & 419 & 312 & 640 & 579 & 504 \\
14 & 768 & 377 & 167 & 1{,}930 & 1{,}461 & 886 & 2{,}592 & 2{,}407 & 1{,}966 \\
16 & 2{,}222 & 666 & 289 & 7{,}411 & 4{,}317 & 2{,}475 & 10{,}598 & 9{,}033 & 7{,}369 \\
18 & 8{,}289 & 1{,}289 & 466 & 26{,}302 & 13{,}741 & 6{,}747 & 40{,}161 & 33{,}931 & 27{,}588 \\
20 & 29{,}435 & 2{,}297 & 756 & 87{,}822 & 40{,}863 & 15{,}747 & 152{,}171 & 124{,}213 & 89{,}095 \\
22 & 93{,}824 & 3{,}376 & 1{,}203 & 302{,}145 & 99{,}027 & 40{,}533 & 586{,}810 & 428{,}109 & 315{,}798 \\
24 & 252{,}766 & 4{,}527 & 1{,}438 & 1{,}073{,}097 & 200{,}716 & 52{,}657 & 2{,}255{,}549 & 1{,}406{,}007 & 784{,}969 \\
\end{tabular}
\end{ruledtabular}
\end{table*}

Circuits for the dense model are expensive (\cref{sec:resources}), so the relevant hardware target is a sparse SYK model, in which each side keeps only $kN$ randomly chosen quartets with rescaled variance, $\overline{J_{ijkl}^2}=3!J^2\binom N4/(N^3kN)$, and the same quartets and couplings on both sides so that the $\mathbb Z_4$ symmetry is kept. Such models retain the low-energy gravitational features of SYK~\cite{XuSusskindSuSwingle2020,GarciaGarciaSparse2021} and support the traversable wormhole of the MQ model for some range of the parameters~\cite{Caceres2021}. We repeated the analysis for $k=4$ and $8$ at $N=12$--$24$. The TFD fidelity, $\beff$, and the size fraction $f$ are essentially unchanged. The ground state, however, is much sparser in the size basis (\cref{tab:sparse}): at $\mu=0.32$, $K_{0.99}$ is $13$ ($k=8$) and $39$ ($k=4$) times smaller than for dense couplings at $N=20$, and $56$ and $176$ times smaller at $N=24$. The growth rate of $S_1$ between $N=12$ and $20$ drops from $0.30$ (dense) to $0.21$ ($k=8$) and $0.16$ ($k=4$) at $\mu=0.32$, and from $0.48$ to $0.32$ and $0.27$ at $\mu=0.16$. The reason is that the Porter--Thomas equivalence of all strings in a shell is broken. At low orders only strings generated by products of the $kN$ Hamiltonian quartets are populated, a vanishing fraction of each shell as $N$ grows. \Cref{thm:bound} still holds, but it is far from saturated. A rough count reproduces these rates to within about $20\%$. If the populated strings are products of $m\approx fN/4$ of the $kN$ quartets, their number grows as $\exp[kN\,h(f/4k)]$. With the size fractions at $N=24$ this gives exponents $0.17$ ($k=4$) and $0.19$ ($k=8$) at $\mu=0.32$, and $0.32$ and $0.36$ at $\mu=0.16$, against the measured $0.16$, $0.21$, $0.27$, and $0.32$. The same counting shows that the dominant support of sparse models can be enumerated from the Hamiltonian quartets alone, which is why classical selection remains close to optimal for them (\cref{sec:emul}). Sparse couplings are therefore doubly favorable for SKQD: they shorten the circuits and they shrink the subspace.

\subsection{SKQD emulation: sampling overhead and Krylov-state sizes}
\label{sec:emul}

\begin{figure*}[t]
\centering
\includegraphics[width=\textwidth]{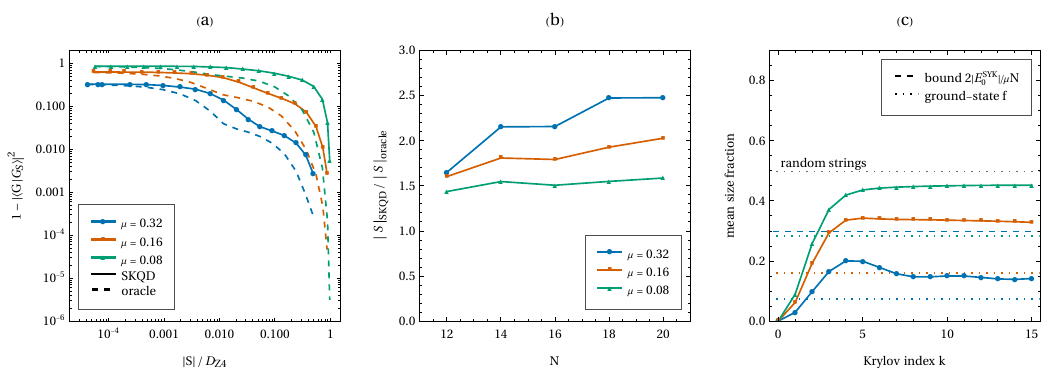}
\caption{Noiseless SKQD with $d=16$ Krylov states; panels (a) and (c) are for $N=20$. (a) Infidelity of the SKQD vector versus subspace size (solid) and of the oracle subspace of equal size (dashed). (b) Ratio of SKQD to oracle subspace sizes needed for infidelity $10^{-2}$. (c) Mean size fraction of the Krylov states $e^{-iHk\delta t}\Iket$ versus the Krylov index $k$ (symbols), the energy-conservation bound of \cref{eq:krylovbound} (dashed, shown where it is below $0.6$), and the size fraction of the ground state (dotted).}
\label{fig:skqd}
\end{figure*}

We emulated SKQD exactly up to $N=20$. Krylov states were propagated with $\delta t=\pi/(E_{\max}-E_0)$ (\cref{sec:skqd}) in the $Q=0$ sector, $M$ bitstrings were drawn from each of $d=16$ states, and $H$ was diagonalized in the union. \Cref{fig:skqd}(a) compares the result with the oracle subspace of the same size. Krylov sampling selects good configurations but not optimally. To reach infidelity $10^{-2}$ it needs a subspace $1.4$--$2.5$ times as large as the oracle at $N=12$--$20$ [\cref{fig:skqd}(b)]. The ratio grows with $N$, from $1.65$ to $2.48$ at $\mu=0.32$ and from $1.60$ to $2.03$ at $\mu=0.16$ between $N=12$ and $20$. Panel (c) explains why. The Krylov states carry the energy of $\Iket$, which lies above $E_0$ by an extensive amount. After a few steps their size distribution saturates at a mean size larger than that of the ground state, although still below the bound of \cref{eq:krylovbound} and well below $N/2$ for $\mu\ge0.16$. Configurations typical of the ground state are thus sampled less often than their weight. The early Krylov states, which stay close to $\Iket$, supply the small-size configurations. These data do not establish that the overhead stays subexponential at larger $N$. The late Krylov states are larger than the ground state, and if their weights within a shell are uncorrelated with those of the ground state, the number of samples needed to cover the ground-state shells grows with this mismatch. The exponent of \cref{cor:kappa} is therefore a lower bound on the cost of SKQD, not a statement about its scaling.

The KQD energy with the same exact Krylov vectors converges rapidly: at $N=20$ and $d=10$ the relative error is $7\times10^{-7}$, $6\times10^{-5}$, and $2\times10^{-3}$ for $\mu=0.32$, $0.16$, and $0.08$ [\cref{fig:resources}(a)]. Condition (b) of \cref{sec:conditions} is comfortably satisfied. Condition (a) holds only in a weaker form: the reference weight $p_0$ decays exponentially, but only by $0.020$, $0.031$, and $0.052$ per Majorana at $\mu=0.32$, $0.16$, and $0.08$ [\cref{fig:resources}(b)]. This decay rate differs from the ratio $-\ln p_0/N$ quoted in \cref{sec:pt} by the intercept. The fits give $p_0\simeq0.45$, $0.19$, and $0.05$ at $N=40$.

\begin{table*}[t]
\caption{Classical selection versus SKQD at infidelity $10^{-2}$. For each $(N,\mu)$: sector dimension, oracle subspace size (mean over realizations), and the subspace sizes of CIPSI-type selected CI, SKQD ($d=16$), size truncation, and ideal sampling from $\ket G$, relative to the oracle (means over realizations), the total SKQD shots relative to $\dsec$, and the participation entropy $S_1$ in the size basis compared with the left--right entanglement $S_L$ (the participation entropy in the Schmidt basis). Realizations: $8$ ($N=12$, $14$), $6$ ($N=16$), and $1$ ($N=20$, selected CI only, matrix-free code) for dense couplings; $3$ for sparse couplings with $kN$ quartets at $N=16$. For dense couplings the spread between realizations is at most $\pm3\%$ (CIPSI), $\pm5\%$ (SKQD), and $\pm6\%$ (size truncation). $S_1$ and $S_L$ are averages over the exact ground states of \cref{sec:results}. Methods are described in \cref{app:emul}.}
\label{tab:classical}
\begin{ruledtabular}
\begin{tabular}{lrr rr ccccc cc}
 & $N$ & $\mu$ & $\dsec$ & oracle & CIPSI & SKQD & trunc. & ideal & shots$/\dsec$ & $S_1$ & $S_L$\\
\hline
dense & 12 & 0.32 & 992 & 312 & 1.02 & 1.68 & 1.57 & 1.19 & 5.0 & 1.74 & 3.68 \\
 & 12 & 0.16 & 992 & 535 & 1.05 & 1.55 & 1.51 & 1.14 & 5.2 & 3.80 & 2.77 \\
 & 12 & 0.08 & 992 & 662 & 1.10 & 1.42 & 1.24 & 1.10 & 5.2 & 5.14 & 1.89 \\
 & 14 & 0.32 & 4{,}096 & 793 & 1.02 & 1.96 & 1.39 & 1.27 & 3.3 & 2.23 & 4.28 \\
 & 14 & 0.16 & 4{,}096 & 1{,}986 & 1.07 & 1.72 & 1.61 & 1.17 & 5.2 & 4.48 & 3.41 \\
 & 14 & 0.08 & 4{,}096 & 2{,}615 & 1.14 & 1.49 & 1.23 & 1.12 & 5.6 & 6.15 & 2.45 \\
 & 16 & 0.32 & 16{,}512 & 2{,}472 & 1.03 & 2.21 & 2.55 & 1.40 & 3.2 & 2.59 & 4.92 \\
 & 16 & 0.16 & 16{,}512 & 7{,}561 & 1.08 & 1.79 & 1.62 & 1.20 & 5.2 & 5.16 & 4.00 \\
 & 16 & 0.08 & 16{,}512 & 10{,}497 & 1.23 & 1.51 & 1.18 & 1.13 & 6.3 & 7.43 & 2.64 \\
 & 20 & 0.32 & 261{,}632 & 33{,}053 & 1.03 & -- & -- & -- & -- & 3.40 & 6.20 \\
 & 20 & 0.16 & 261{,}632 & 95{,}939 & 1.05 & -- & -- & -- & -- & 6.45 & 5.27 \\
\hline
$k=8$ & 16 & 0.32 & 16{,}512 & 661 & 1.02 & 3.37 & 7.3 & 1.51 & 1.0 & 2.03 & 4.92 \\
 & 16 & 0.16 & 16{,}512 & 4{,}587 & 1.07 & 2.43 & 2.7 & 1.29 & 3.5 & 4.29 & 4.01 \\
$k=4$ & 16 & 0.32 & 16{,}512 & 323 & 1.01 & 3.96 & 23 & 1.45 & 0.5 & 1.86 & 4.91 \\
 & 16 & 0.16 & 16{,}512 & 2{,}914 & 1.07 & 3.14 & 4.4 & 1.36 & 2.6 & 3.89 & 4.02 \\
\end{tabular}
\end{ruledtabular}
\end{table*}

\emph{Classical selection.} The oracle bounds classical methods as well as SKQD, so the relevant comparison is between the two. \Cref{tab:classical} compares SKQD with two classical selections and with ideal sampling from $\ket G$ in independent realizations at $N=12$--$16$, and with selected CI alone at $N=20$ (details in \cref{app:emul}). Size truncation keeps all strings up to a given size, in random order within the last shell. The CIPSI-type selection~\cite{Huron1973,HolmesTubmanUmrigar2016} repeatedly adds the configurations with the largest first-order amplitudes $|\bra xH\ket{\psi_\cS}|/|E_\cS-H_{xx}|$. To reach infidelity $10^{-2}$ with dense couplings, CIPSI needs $1.02$--$1.08$ times the oracle subspace at $\mu\ge0.16$ ($1.10$--$1.23$ at $\mu=0.08$), SKQD $1.4$--$2.2$ times, and size truncation $1.2$--$2.6$ times. At $N=20$ CIPSI needs $1.03$ and $1.05$ times the oracle at $\mu=0.32$ and $0.16$, against $2.48$ and $2.03$ for SKQD [\cref{fig:skqd}(b), a different realization]. Even ideal sampling from the ground state itself needs $1.1$--$1.4$ times the oracle. For dense couplings size truncation is comparable to SKQD and better at $\mu=0.08$. For sparse couplings it fails ($2.7$--$23$ times the oracle), while CIPSI remains within $7\%$ of it. The Porter--Thomas structure explains this: within a shell, no method can do better than ranking the amplitudes, and first-order perturbation theory ranks them well unless $\mu$ is small. Our SKQD ratios agree with \cref{fig:skqd}(b) to within $10\%$ at the overlapping sizes. A classical graph-search selection was recently found to outperform SKQD for several Heisenberg Hamiltonians as well~\cite{Rosanowski2026}.

SKQD also needs many shots. Reaching infidelity $10^{-2}$ took $3$--$6$ times the sector dimension in total for dense couplings, or $5$--$10$ shots per retained configuration. Ideal sampling is not cheaper in this respect: at $N=16$ it needs $69$--$73$ ($\mu=0.32$) and $38$--$40$ ($\mu=0.16$) shots per oracle configuration to reach the same infidelity, against $21$--$23$ and $11$--$12$ for SKQD. This too follows from the shell structure: $M$ draws from a shell of $C$ configurations with $\chi^2_1$ weights capture a weight fraction $1-(1+2M/C)^{-3/2}$, so capturing $99\%$ of a shell needs $M\approx10C$, even when sampling the ground state itself. Amplitude amplification of unsampled configurations~\cite{Stockinger2026} addresses this bottleneck.

\subsection{Entanglement from SKQD vectors}
\label{sec:entbias}

\begin{figure*}[t]
\centering
\includegraphics[width=\textwidth]{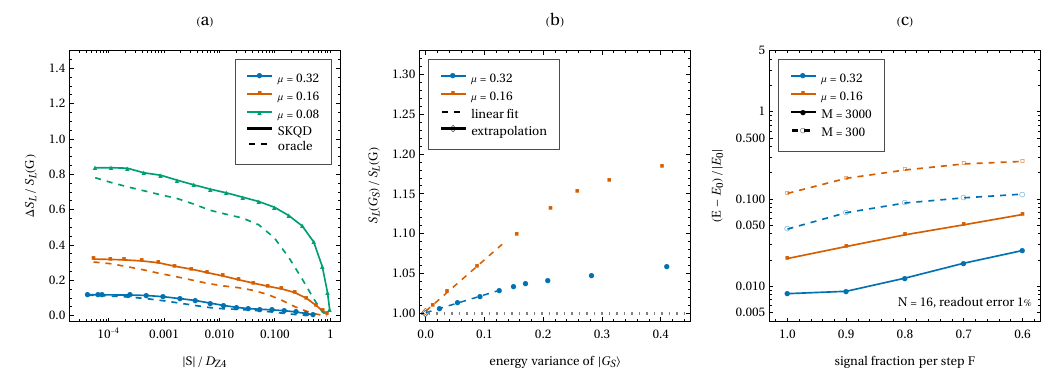}
\caption{Panels (a) and (b) are for $N=20$, panel (c) for $N=16$. (a) Relative error of the left--right entanglement computed from the SKQD vector (solid) and from the oracle subspace (dashed); truncation overestimates $S_L$. (b) $S_L$ of SKQD vectors versus their energy variance, with linear extrapolation from the three most accurate points (lines) to zero variance (open diamonds); exact value $=1$. (c) SKQD energy error under global depolarizing noise with signal fraction $F^k$ for the $k$-th Krylov state and $1\%$ readout error, with $\mathbb Z_4$ post-selection, for $M=300$ (open, dashed) and $3000$ (filled, solid) shots per state, i.e., $4.8\times10^3$ and $4.8\times10^4$ shots in total at $\dsec=1.65\times10^4$.}
\label{fig:ent}
\end{figure*}

\Cref{fig:ent}(a) shows the left--right entanglement computed from SKQD vectors through \cref{eq:rhoL}. Truncation \emph{overestimates} $S_L$, for SKQD and for the oracle subspace alike. With $10$--$14\%$ of the sector the bias at $N=20$ is $3\%$, $16\%$, and $59\%$ for $\mu=0.32$, $0.16$, and $0.08$. The sign is fixed by \cref{eq:rhoL}, and for small subspaces by \cref{lem:ent}: every configuration is maximally entangled on its own, and a truncated superposition of few configurations has not yet built up the cancellations that lower $S_L$ to its ground-state value. This is the opposite of the familiar bound $S\le\ln|\cS|$, which holds only in bases aligned with the bipartition.

The bias can be controlled with a standard tool of selected configuration interaction. The energy variance $\sigma^2=\langle H^2\rangle-\langle H\rangle^2$ of the SKQD vector is computable classically and vanishes for the exact eigenstate, and $S_L$ is close to linear in $\sigma^2$ near convergence [\cref{fig:ent}(b)]. We extrapolate linearly from the three most accurate subspaces. At $N=16$ this gives $S_L=4.925$ versus the exact $4.924$ at $\mu=0.32$, and $3.999$ versus $3.989$ at $\mu=0.16$, compared with raw values $4.936$ and $4.024$ from the largest subspaces. At $N=20$ the best subspaces, with $49\%$ ($\mu=0.32$) and $87\%$ ($\mu=0.16$) of the sector, reach $\sigma^2=0.024$ and $0.012$, and the error drops from $0.6\%$ to $0.05\%$ and from $1.0\%$ to $0.2\%$. Using only subspaces with $\sigma^2>0.08$, at most $24\%$ and $55\%$ of the sector, it drops from $2.1\%$ to $0.1\%$ and from $5.9\%$ to $0.9\%$. The extrapolation thus removes most of the bias once the variance is small. At $\mu=0.08$, where all subspaces are far from convergence, it helps less ($19\%\to11\%$ at $N=16$). R\'enyi-2 entropies behave in the same way.

\subsection{Trotter error}
\label{sec:trotter}
Because SKQD only uses the quantum states to select configurations, it is insensitive to errors that preserve their support. We tested this with gate-level first-order Trotterization at $N=16$ (\cref{app:emul}). With a single Trotter step per Krylov increment, the Trotterized Krylov states have fidelity as low as $0.95$ ($\mu=0.32$) and $0.90$ ($\mu=0.16$) with the exact ones. Yet the SKQD energy and infidelity are statistically indistinguishable from those obtained with exact states: at $M=3000$ shots per state and $\mu=0.32$, the relative energy error is $7.6\times10^{-3}$ with one Trotter step versus $8.0\times10^{-3}$ with exact evolution ($5.0\%$ and $5.3\%$ of the correlation energy $E_0-E_I$, with $E_I=-\mu N/2$). Coarse Trotterization is therefore adequate at this size, which reduces the circuit depth by the number of steps saved. How the error of a single step grows with $N$~\cite{Childs2021} remains to be checked beyond $N=16$.

\subsection{Noise}
\label{sec:noise}
Sample-based diagonalization is robust to noise in a specific sense: matrix elements are computed exactly, so $E_\cS\ge E_0$ for any set of sampled configurations. Spurious configurations enlarge the subspace but cannot bias the energy below $E_0$. We modeled hardware noise as a global depolarizing channel with signal fraction $F_k=F^k$ for the $k$-th Krylov circuit, together with $1\%$ readout error per qubit (\cref{app:emul}). \Cref{fig:ent}(c) shows the result at $N=16$. As the deep circuits become noise dominated ($F=0.6$ gives $F_{15}\approx5\times10^{-4}$), the energy error grows smoothly, from $0.8\%$ to $2.5\%$ at $\mu=0.32$ and from $2.0\%$ to $6.4\%$ at $\mu=0.16$ for $M=3000$. Because $E_0$ contains the trivial term $-\mu N/2$, these correspond to $5\%$ to $16\%$ and $5\%$ to $17\%$ of the correlation energy. The loss reflects the reduced number of signal shots: noise cannot lower the energy below $E_0$.

The $\mathbb Z_4$ check rejects all single readout errors and three quarters of depolarized shots. Because configurations with $Q\ne0$ decouple from the $Q=0$ block of $H_\cS$, post-selection leaves the energy unchanged to machine precision while reducing the subspace by a factor of $1.4$--$1.6$ at $F=1$ and $3.7$--$3.8$ at $F=0.6$. A further self-consistent size window, which discards sizes above the support of the SKQD vector, has little effect at $N=16$, where the cut ($n_{\rm cut}=8$--$12$) lies near the typical noise size $N/2$. Its rejection improves with $N$: the fraction of random strings below a fixed size fraction $n_{\rm cut}/N<\frac12$ decays as $e^{-N[\ln2-h(n_{\rm cut}/N)]}$, whereas the ground-state support stays at $n_{\rm cut}/N\simeq f+O(N^{-1/2})$. Together with the Krylov-state bound of \cref{eq:krylovbound}, operator size thus offers a physically motivated filter whose power grows with system size. The depolarizing model is optimistic in one respect. Amplitude damping drives qubits toward $\ket0$, that is, toward $\Iket$ and small sizes. A single decay is caught by the $\mathbb Z_4$ check, but four decays preserve $Q$ and land near the ground-state support, where the size window cannot reject them (cf.\ \Cref{sec:hardware}).

%%%%%%%%%%%%%%%
%
%%%%%%%%%%%%%%%
\section{Resources and the regime beyond exact diagonalization}
\label{sec:resources}

\begin{figure*}[t]
\centering
\includegraphics[width=\textwidth]{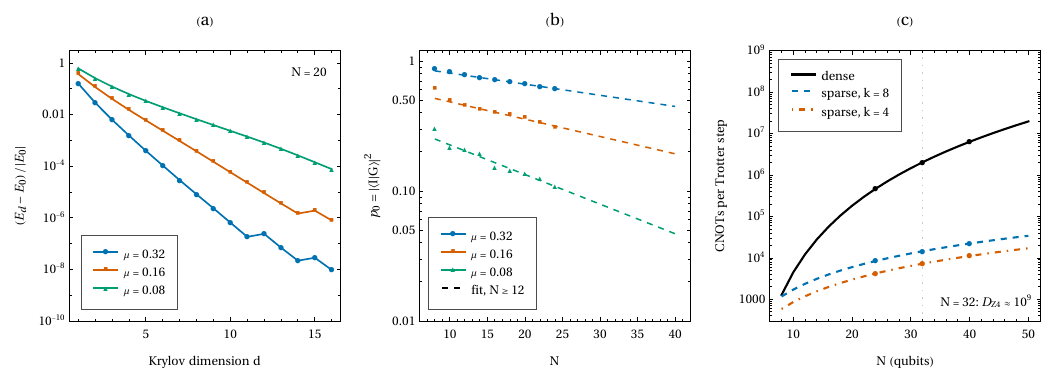}
\caption{(a) KQD energy error versus Krylov dimension with exact Krylov vectors. (b) Weight of the reference configuration in the ground state, with exponential fits for $N\ge12$ extrapolated to $N=40$. (c) CNOTs per first-order Trotter step of $H_L+H_R$ in the size encoding (Jordan--Wigner, all-to-all connectivity) for dense couplings and for sparse couplings with $kN$ quartets.}
\label{fig:resources}
\end{figure*}

\subsection{Circuits}
In the size encoding the reference state needs no gates, and each Krylov circuit is a product of Trotter steps of $H_L+H_R$ followed by the diagonal factor $e^{-iH_{\rm int}\tau}$, which costs only single-qubit rotations. By \cref{eq:z4}, each quartet $(ijkl)$ contributes two commuting Pauli rotations of equal weight $w=(j-i+1)+(l-k+1)$, whose mean over quartets is $\bar w=0.4N+2.4$. With a CNOT ladder, a weight-$w$ rotation costs $2(w-1)$ CNOTs. A first-order Trotter step of the dense model therefore requires $4\binom N4(\bar w-1)$ CNOTs: $4.7\times10^5$ at $N=24$, $2.0\times10^6$ at $N=32$, and $6.4\times10^6$ at $N=40$ [\cref{fig:resources}(c)]. Sparse SYK models, which keep $kN$ quartets and retain the low-energy gravitational features~\cite{XuSusskindSuSwingle2020,GarciaGarciaSparse2021,Caceres2021}, reduce this to $7.3\times10^3$ ($k=4$) and $1.5\times10^4$ ($k=8$) CNOTs per step at $N=32$. Because SKQD uses the circuits only to select configurations, the Trotter step can be coarse (\cref{sec:trotter}), and one or two steps per Krylov increment suffice. The Krylov dimension must, however, grow with $N$. Since $\delta t=\pi/(E_{\max}-E_0)\propto1/N$, a fixed $d$ spans a physical time $d\,\delta t\propto d/N$, while the Krylov-state sizes saturate only after a time of order $1/J$ [\cref{fig:skqd}(c)]. Scaling $d\propto N$ from $d=16$ at $N=20$ gives $d\approx26$ at $N=32$, and with one Trotter step per increment the deepest circuit for sparse MQ at $N=32$ contains $2$--$4\times10^5$ CNOTs. In a fault-tolerant setting the relevant count is that of arbitrary-angle rotations, two per quartet plus $N$ per step: $7.2\times10^4$ for dense couplings and $288$ ($k=4$) to $544$ ($k=8$) for sparse ones at $N=32$, each costing about $3\log_2(1/\delta)$ T gates at synthesis precision $\delta$. A Bravyi--Kitaev encoding~\cite{BravyiKitaev2002} would reduce the weights to $O(\log N)$ while keeping the size basis diagonal: its computational states are still occupation-number states, related to ours by an invertible binary relabeling. The size, the $\mathbb Z_4$ charge, and $H_{\rm int}$ (now a sum of $Z$ strings of weight $O(\log N)$) therefore stay diagonal, and $\Iket=\ket{0\cdots0}$. The counts above assume all-to-all connectivity; on heavy-hex hardware, routing adds overhead. These are early fault-tolerant rather than present-day circuit sizes. The $\mathbb Z_4$ check and the size window of \cref{sec:noise} are the natural first lines of defense against noise. Each retained configuration costs five to ten shots (\cref{sec:emul}), so a subspace of $10^7$ configurations requires of order $10^8$ executions of these circuits. We have not turned these counts into a fault-tolerant resource estimate. The synthesis of the arbitrary-angle rotations, the overhead of the code, and above all the wall-clock time of $10^8$ executions of $10^5$-gate circuits are left out, and the last may well be the binding constraint. The gate counts are an input to such an estimate, not a substitute for it.

\subsection{Where SKQD can go beyond exact diagonalization}
Exact diagonalization of the coupled model in the present basis has reached $N=26$~\cite{AletHanadaJevickiPeng2021}, and our own calculations stop at $N=24$. At $N=32$ the $Q=0$ sector has $\dsec\simeq1.1\times10^9$ states. The ground state is real, so one vector occupies about $9$~GB, and matrix-free Lanczos is feasible on present machines; it is cheap for sparse couplings, which have only $kN$ quartets per side, and demanding for dense ones. At $N=40$, $\dsec\simeq2.7\times10^{11}$ and one vector occupies about $2$~TB. This is the scale of the largest distributed-memory calculations for spin systems, which reached a sector dimension of $3.2\times10^{11}$ for $50$ spins~\cite{WietekLauchli2018}. We therefore regard $N=32$ as a benchmark that exact methods can still check, and $N\simeq40$ as the frontier beyond which they cannot. The sampled subspace must contain at least the oracle subspace, and we take $99\%$ of the weight as the working criterion. \Cref{tab:regime} collects our estimates of $K_{0.99}$ at these two sizes. For dense couplings we use the Porter--Thomas shell model with the hard-core-quartet size distribution of \cref{sec:pt}, with $f$ between $f_\infty$ and $f(24)$. With $f(N)$ as the only input it reproduces $K_{0.99}$ at $N=24$ to within $10\%$ (ratios $0.98$, $0.90$, and $0.96$ at $\mu=0.32$, $0.16$, and $0.08$). Between $N=24$ and $40$ it gives a growth of $0.63$--$0.71$ bits per Majorana at $\mu=0.32$ and $0.73$--$0.87$ at $\mu=0.16$, that is $1.8$--$2.0$ and $1.4$--$1.6$ times $\kappa_\infty$: at $N=32$--$40$ and $\mu=0.32$ one still has $fN\approx2$--$3$, so the shell effect persists. An extrapolation with $\kappa_\infty$ from $N=24$ would therefore underestimate $K_{0.99}$ by factors of $3$--$6$ at $N=32$ and $9$--$52$ at $N=40$. Observables that need more than $99\%$ of the weight cost more: $K_{0.999}$ is $0.8$--$1.0\times10^8$ ($\mu=0.32$) and $2.5$--$4.3\times10^8$ ($\mu=0.16$) at $N=32$. For sparse couplings we continue the finite-$N$ growth rate. The sparse entries rest on three realizations per size, and $K_{0.99}$ of the sparse models grows irregularly from one size to the next (\cref{tab:sparse}), so they are orders of magnitude only; at $N=32$ they can be replaced by an exact calculation. Krylov sampling multiplies these numbers by the overhead of \cref{sec:emul}, a factor of $2.0$--$2.5$ at $N=20$ for $\mu\ge0.16$, whose growth with $N$ is not known.

\begin{table*}[t]
\caption{Estimated oracle subspace size $K_{0.99}$ at $N=32$ and $40$, compared with $\dsec=1.1\times10^9$ and $2.7\times10^{11}$. Dense: Porter--Thomas shell model with the hard-core-quartet size distribution, for $f$ between $f_\infty$ and $f(24)$; it reproduces $K_{0.99}$ at $N\le24$ to within $10\%$.
Sparse: least-squares fit of $\ln K_{0.99}$ over $N=16$--$24$, range $\pm1\sigma$ of the slope. Numbers are orders of magnitude.
}
\label{tab:regime}
\begin{ruledtabular}
\begin{tabular}{llccc}
couplings & $\mu/J$ & $K_{0.99}$ (exact) & $N=32$ & $N=40$\\
\hline
dense & 0.32 & 252{,}766 ($N=24$) & $5$--$6\times10^{6}$ & $3$--$6\times10^{8}$ \\
dense & 0.16 & 1{,}073{,}097 ($N=24$) & $0.7$--$1.2\times10^{8}$ & $0.34$--$1.6\times10^{10}$ \\
dense & 0.08 & 2{,}255{,}549 ($N=24$) & $2$--$5\times10^{8}$ & $3$--$9\times10^{10}$ \\
sparse, $k=8$ & 0.32 & 4{,}527 ($N=24$) & $3$--$5\times10^{4}$ & $2$--$4\times10^{5}$ \\
sparse, $k=8$ & 0.16 & 200{,}716 ($N=24$) & $0.8$--$2\times10^{7}$ & $3$--$9\times10^{8}$ \\
sparse, $k=4$ & 0.32 & 1{,}438 ($N=24$) & $9\times10^{3}$ & $3$--$6\times10^{4}$ \\
sparse, $k=4$ & 0.16 & 52{,}657 ($N=24$) & $1$--$3\times10^{6}$ & $2$--$8\times10^{7}$ \\
\end{tabular}
\end{ruledtabular}
\end{table*}

The picture that emerges is consistent with the cost law. At $\mu\simeq0.32$ ($\beff J\simeq3$) a $99\%$ subspace at $N=32$ requires $5$--$6\times10^6$ configurations for dense couplings and $10^4$ ($k=4$) to a few $\times10^4$ ($k=8$) for sparse ones, well below $\dsec$ and within reach of large-scale sparse diagonalization; even at $N=40$ the sparse estimate stays at $3\times10^4$--$4\times10^5$. At $\mu\simeq0.16$ ($\beff J\simeq6$--$7$ at finite $N$) the requirement rises to $0.7$--$1.2\times10^8$ for dense and $10^6$--$2\times10^7$ for sparse couplings, and at $\mu\lesssim0.08$ the subspace approaches a sizable fraction of the sector, so that SKQD offers no advantage over exhaustive methods. The window $\beff J\simeq3$--$7$ is not where the gravitational description is cleanest; it is where the wormhole is short. This is precisely the trade-off that the cost law predicts. Sparse couplings, which are also the hardware-friendly choice, enlarge the window substantially. These estimates compare SKQD with exact diagonalization. A claim of quantum advantage must instead be measured against classical selected CI, which up to $N=20$ came closer to the oracle than SKQD (\cref{sec:emul}). Whether SKQD can beat it at $N=32$--$40$ remains open.

\section{Hardware calibration on a superconducting processor}
\label{sec:hardware}

\begin{figure*}[t]
\centering
\includegraphics[width=\textwidth]{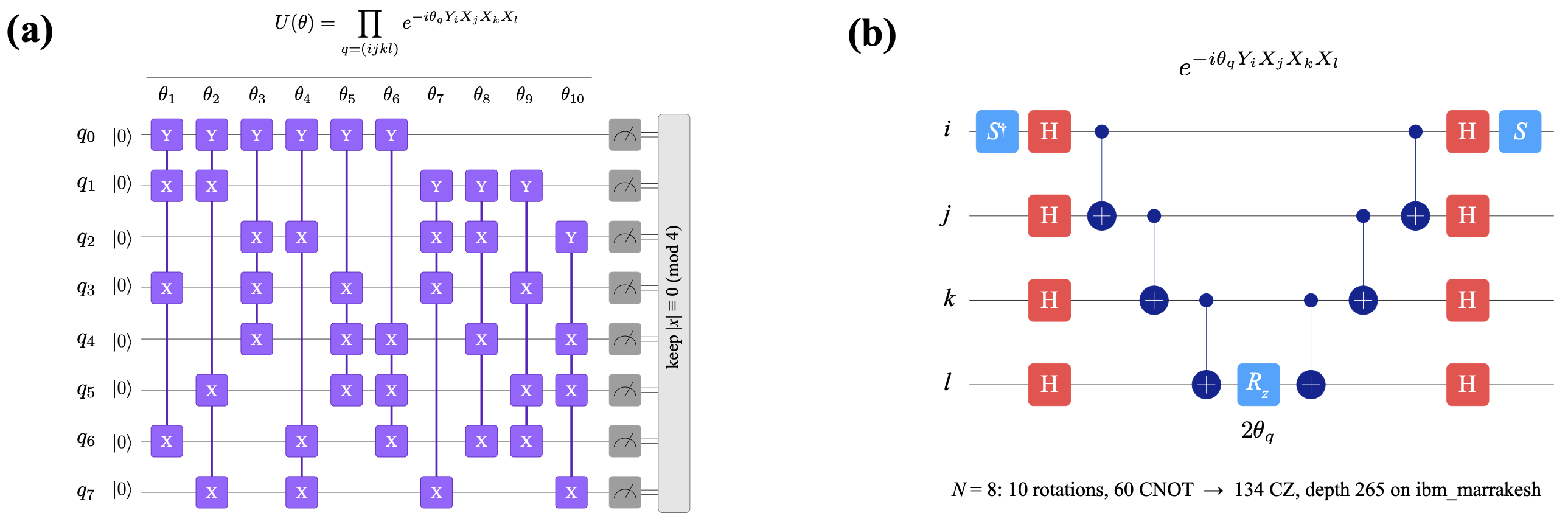}
\caption{Hardware circuit for the prepared ground state (E2). (a) $N=8$ qubits start in $\Iket=\ket{0\cdots0}$; one layer of quartet rotations $e^{-i\theta_qY_iX_jX_kX_l}$, one for each Hamiltonian quartet $q=(ijkl)$ with angles trained classically, is followed by a $Z$-basis measurement and $\mathbb Z_4$ post-selection. (b) Each rotation as a basis change, a CNOT ladder and $R_z(2\theta_q)$. On \texttt{ibm\_marrakesh} the $N=8$ circuit compiles to $134$ CZ gates (depth $265$); the $N=12$ circuit (E3, $14$ rotations) to $203$ (depth $435$). Mirror circuits append $U^\dagger$.}
\label{fig:hwcircuit}
\end{figure*}

We ran the size-basis pipeline on the IBM Heron r2 processor \texttt{ibm\_marrakesh} to test its ingredients under real noise. These ingredients are the product reference $\Iket=\ket{0\cdots0}$, the diagonal coupling, the $\mathbb{Z}_4$ filter, and classical diagonalization on sampled configurations. Dense couplings are far beyond present circuit depths, so we used sparse MQ models with $J^R=J^L$. For $N=8$ we used the binary sparse instance of Ref.~\cite{Byun2026}, with $n_q=10$ quartets and couplings $\pm1/\sqrt5$, whose chaotic level statistics were certified there. In the normalization of \cref{eq:H} these couplings correspond to $J_{\rm eff}\simeq1.56$ (matching $\sum J_{ijkl}^2$ to its dense average), so the values $\mu=0.16$, $0.32$, $0.64$, and $1.0$ quoted below for $N=8$ are $\mu/J_{\rm eff}=0.10$, $0.20$, $0.41$, and $0.64$. For $N=12$ we drew our own binary sparse instance~\cite{Tezuka2023} with $n_q=14$ quartets per side. At this $n_q$ the gap ratio~\cite{OganesyanHuse2007,Atas2013} of a single SYK cluster is $\langle r\rangle=0.64$, compared with $0.67$ for dense couplings, close to the Gaussian-symplectic value $0.674$ expected for $N=12\equiv4\pmod8$ (the orthogonal and unitary values are $0.531$ and $0.600$). The instance was fixed before any run, by choosing the fewest two-qubit gates among those of eight scanned instances that have $\langle r\rangle\ge0.60$ (six of them). This choice may favor atypically shallow instances. Circuits were compiled with Qiskit~\cite{Qiskit2024} and executed with dynamical decoupling~\cite{ViolaKnillLloyd1999} and Pauli twirling~\cite{WallmanEmerson2016}. No further error mitigation was applied to the samples. In total we collected $7.7\times10^5$ shots in four jobs: E1 (run twice), E2, and E3.

\begin{figure*}[t]
\centering
\includegraphics[width=\textwidth]{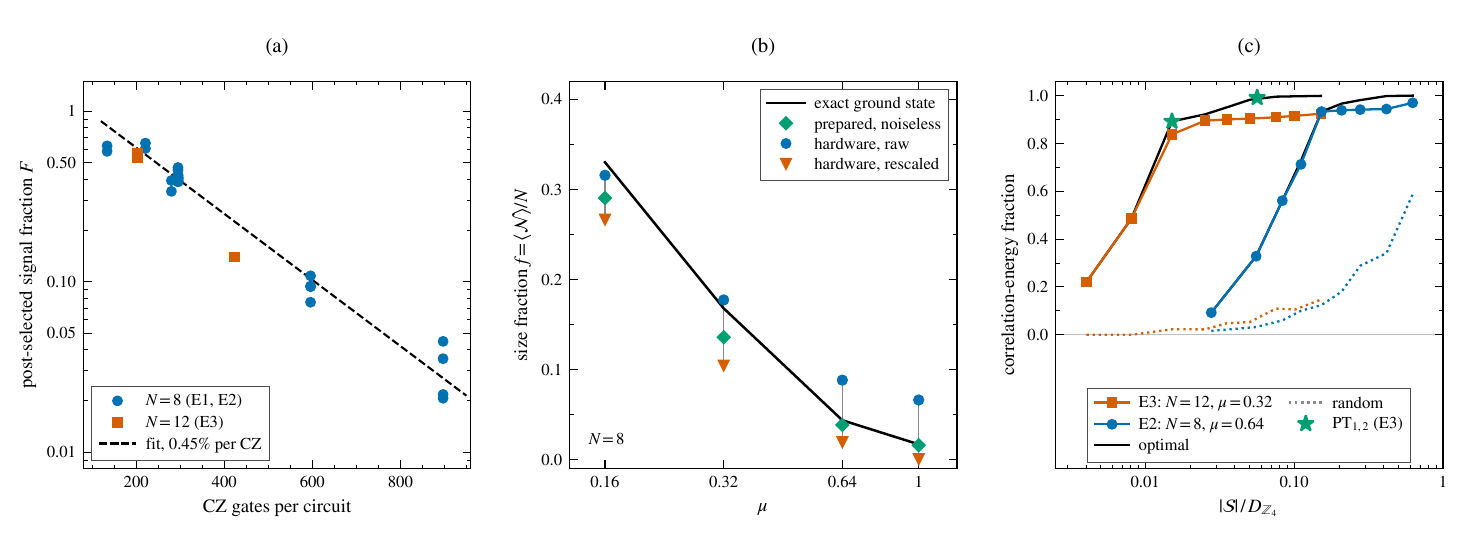}
\caption{Experiments on \texttt{ibm\_marrakesh}. (a) Post-selected signal fraction $F$ versus the number of CZ gates, from \cref{eq:Fpost} and, at $134$ gates, from the mirror circuits as $\sqrt{F_{\rm mir}}$, for $N=8$ (circles) and $N=12$ (squares), with an exponential fit to the $N=8$ data beyond $200$ gates; amplitude damping biases $F$ upward (see text). (b) Size fraction of the prepared ground state at $N=8$: raw hardware value (circles), value rescaled with a uniform noise model and the mirror estimate of $F$ (triangles), noiseless prepared state (diamonds), and exact ground state (line). (c) Correlation-energy fraction $\phi$ [\cref{eq:phi}] of subspaces built from the $n$ most frequent hardware configurations, versus $n/D_{\mathbb{Z}_4}$, for $N=12$, $\mu=0.32$ and $N=8$, $\mu=0.64$, compared with the optimal subspace (line), random subspaces (dotted), and the first- and second-order perturbative supports PT$_{1,2}$ (stars; PT here stands for perturbation theory, not Porter--Thomas).}
\label{fig:hardware}
\end{figure*}

\textit{Signal fraction.} The $\mathbb{Z}_4$ pass rate cannot measure the signal on the device. For noisy circuits it is $0.25$--$0.33$ at $N=8$, close to the value $D_{\mathbb{Z}_4}/2^N=0.281$ expected for uniform noise, and $0.27$ at $N=12$, above the uniform value $0.242$, because device noise is biased toward small sizes. We therefore estimate the signal from the return weight $p_0$ on $\Iket$ among post-selected shots. Model the post-selected distribution as a fraction $F$ of the noiseless distribution plus noise spread over the sector: $p_0^{\rm hw}=F\,p_0^{\rm ideal}+(1-F)/D_{\mathbb{Z}_4}$. Solving for $F$ gives
\begin{equation}
F=\frac{p_0^{\rm hw}-1/D_{\mathbb{Z}_4}}{p_0^{\rm ideal}-1/D_{\mathbb{Z}_4}},
\label{eq:Fpost}
\end{equation}
where $p_0^{\rm ideal}$ is computed classically for the executed circuit. Mirror circuits $UU^\dagger$~\cite{Proctor2022}, whose ideal output is $\Iket$, need no classical simulation but have twice the gates: their signal fraction $F_{\rm mir}$ gives $F\simeq\sqrt{F_{\rm mir}}$ for $U$ if both halves contribute equally. For the preparation circuits the two estimates differ: \cref{eq:Fpost} gives $0.88$--$0.90$ ($N=8$, $134$ gates) and $0.53$--$0.56$ ($N=12$, $203$ gates), while the mirror circuits give $0.58$--$0.63$ and $0.37$. Both estimates are biased upward by amplitude damping, which drives qubits toward $\ket0$ and hence toward $\Iket$, so the values of $F$ below are upper bounds. Randomized mirror circuits, whose ideal output is a random bitstring~\cite{Proctor2022}, would remove this bias. For $N=8$, $F$ falls by $0.45\%$ per CZ gate beyond $200$ gates [\cref{fig:hardware}(a)]. The $N=12$ points lie below this trend: the mirror circuit with $423$ gates gives $F=0.14$, against $0.23$ from the $N=8$ fit. At $N=8$, $F$ from \cref{eq:Fpost} goes from $0.60$--$0.65$ at $221$ gates to $0.4$ at $295$, $0.09$ at $596$, and $0.02$ at $897$. Repeated runs agree to $\pm0.03$.

\textit{Krylov sampling (E1).} A single first-order Trotter step of $H_L+H_R$ preserves $Q$ exactly but costs $295$ CZ gates at $N=8$. Only about $11\%$ of all shots both pass the $\mathbb Z_4$ filter and carry signal ($F\simeq0.4$ of the roughly $28\%$ that pass). We measure the quality of a subspace $\cS$ by the fraction of the correlation energy that it recovers,
\begin{equation}
\phi(\cS)=\frac{E_\cS-E_I}{E_0-E_I},\qquad E_I=\bra IH\Iket=-\frac{\mu N}2,
\label{eq:phi}
\end{equation}
so that $\phi=0$ for $\cS=\{\Iket\}$ and $\phi=1$ when $E_\cS=E_0$. Unlike the relative error $|E_\cS-E_0|/|E_0|$, it is not dominated by the trivial term $-\mu N/2$. SKQD subspaces built from these samples reach $\phi=0.67$--$0.76$ (standard deviation $0.14$) with $50$ shots per Krylov state. Random $Q=0$ subspaces of equal size reach $\phi=0.54$--$0.58$, so the gain is only about one standard deviation. Real-time Krylov circuits are therefore the first part of the pipeline to fail on present hardware.

\textit{Prepared ground state (E2, E3).} We replaced the Krylov circuits by a single layer of quartet rotations $\prod_q\exp(-i\theta_q Y_iX_jX_kX_l)$, one for each Hamiltonian quartet $q=(ijkl)$ (\cref{fig:hwcircuit}). The circuit needs no Jordan--Wigner strings. Each factor flips four qubits regardless of their occupation, so it conserves fermion parity but not $Q$: on four qubits holding an odd number of excitations it changes the size by $\pm2$. For the trained angles the noiseless $Q=2$ weight is at most $0.3\%$ at $N=8$ and $0.6\%$ at $N=12$. The projected generator $G_q=Y_iX_jX_kX_l(1+Z_iZ_jZ_kZ_l)/2=\frac12(Y_iX_jX_kX_l-X_iY_jY_kY_l)$, which consists of two commuting weight-four rotations, removes this leakage at twice the two-qubit gate count and changes the noiseless fidelity by at most $0.007$. Since the leakage is far below the noise that the $\mathbb Z_4$ check removes on the device (about three quarters of the shots at $N=12$), we kept the cheaper circuit. The angles were trained classically against the exact ground state; these runs therefore calibrate the sampling and post-processing steps, not the Krylov part of SKQD, and how to set the angles beyond exact diagonalization is open. The resulting circuits have $134$ CZ gates at $N=8$ (ground-state fidelity $0.82$--$0.999$) and $203$ CZ gates at $N=12$ (fidelity $0.97$--$0.997$).

Ranking post-selected configurations by their hardware frequency selects the dominant support [\cref{fig:hardware}(c)]. At $N=8$ and $\mu=0.64$, the $11$ most frequent strings are exactly the $11$ largest-weight strings of the ground state, which gives a $0.5\%$ energy error. At $N=12$ and $\mu=0.32$, only about $14\%$ of all shots both pass the filter and carry signal ($10\%$ with the mirror estimate). Even so, the $25$ most frequent configurations, $2.5\%$ of the sector, give $\phi=0.895$, against $0.02$ for random subspaces.

The same samples bracket the size fraction [\cref{fig:hardware}(b)]. The raw value overestimates $f$, because noise pushes sizes toward $N/2$. Rescaling with a uniform noise model and the mirror estimate of $F$ overcorrects, probably because errors inside the circuit propagate into structured, low-size configurations. The noiseless value lies between the two at every coupling, for example $0.105<0.136<0.177$ at $\mu=0.32$.

\textit{What the experiments show.} The hardware selection is as good as, but not better than, first-order perturbation theory. At $N=12$, the support $\{\Iket\}\cup\{\text{quartet strings}\}$ (15 configurations) gives $0.892$. Adding pairwise products (56 configurations) gives $0.992$, which exceeds the hardware value $0.924$ even at $150$ configurations, because the size-eight strings are not resolved above the noise. This parallels the competitiveness of classical selected configuration interaction~\cite{Huron1973} with Krylov sampling at the sizes accessible to exact diagonalization, which we quantify in \cref{sec:emul}. The experiments therefore establish three points. (i) The usable depth is a few hundred two-qubit gates. (ii) The $\mathbb{Z}_4$ check filters noise but does not certify the signal, and the depolarizing model of \cref{app:emul} is optimistic on this point. (iii) Shallow state preparation, made $Q$-conserving with the projected generator where needed, not Krylov evolution, is the viable route at present. At $N\le12$ the experiments make no claim of quantum advantage or of wormhole physics.
%%%%%%%%%%%%%%%
%
%%%%%%%%%%%%%%%
\section{Discussion}
\label{sec:discussion}

We have analyzed sample-based Krylov quantum diagonalization for the ground state of the Maldacena--Qi model. Our results follow from one observation: in the basis of the complex fermions $c_j=(\psi_L^j+i\psi_R^j)/\sqrt2$, the measurement basis of the quantum processor is the operator-size basis of the left SYK model. In this basis the SKQD pipeline acquires a direct physical meaning. The reference state is the infinite-temperature TFD. The coupling is the size operator. The samples are Majorana strings drawn from the size distribution of $A=\sqrt{\rho_{\beff}}$-like operators. The $\mathbb Z_4$ charge detects errors. The left--right entanglement follows from the sampled vector. Energy conservation keeps every Krylov state below a fixed size.

The cost of the classical diagonalization is then controlled by operator size, which in the bulk is a statement about the wormhole. The participation entropy obeys $S_1\le Nh(f)+O(\ln N)$, with $f$ fixed by the equal-time two-sided correlator $\langle i\psi_L\psi_R\rangle$. Because the amplitudes are Porter--Thomas distributed within each size shell, the first step of the bound is saturated up to a universal constant, so the oracle cost exponent \emph{is} $h(f)/\ln2$ at large $N$ (a theorem under the two conditions of \cref{cor:kappa}, extensive size fluctuations and bounded shell kurtosis). Short wormholes, with $\beff J$ of order a few, are exponentially sparse in the size basis. As the throat lengthens, the sparsity of the size basis disappears as $e^{-2\Delta\tilde\ell}$. For longer throats the left--right Schmidt basis is sparser, although it is not accessible to measurement. The regime in which SKQD can most plausibly reach beyond exact diagonalization is therefore not the deep semiclassical regime of the dual geometry. It is the regime of short wormholes, $\beff J\simeq3$--$7$, at $N\simeq40$ and above. A quantum computation there would still be of physical interest if it targets an observable that small systems cannot settle. The natural candidate is the approach of $f(N)$ to its large-$N$ value at $\mu/J\simeq0.16$--$0.2$, where finite-$N$ effects can be separated from the large-$N$ saddle, which, as we found, is not yet possible at $N\le24$; a finite-$N$ prediction from the low-energy Schwarzian description of Ref.~\cite{MaldacenaQi2018} would provide the benchmark.

Several points deserve emphasis. First, the Porter--Thomas structure is what makes the cost \emph{predictable}. The full oracle subspace size follows from the size distribution alone, and the mean of that distribution follows from $\partial E_0/\partial\mu$. A large-$N$ Schwinger--Dyson calculation, or a small quantum computation of $\langle\cN\rangle$, therefore forecasts the classical cost of SKQD before the algorithm is run. Second, finite-$N$ exact diagonalization overestimates the operator size at small $\mu$, because for $\beff J\gtrsim0.4N$ the Schwarzian mode is strongly fluctuating, but at fixed size fraction it underestimates the growth of the oracle subspace, which still carries an $O(\sqrt N)$ correction. Extrapolations should use the cost law with $f_\infty$ rather than a fit to $N\le24$. Third, entanglement computed from truncated subspaces is biased \emph{upward}. This is a direct consequence of \cref{eq:rhoL} and \cref{lem:ent}: every single configuration is maximally entangled. Any quantum-computed value of $S_L$ must therefore be accompanied by a convergence study in $|\cS|$. Fourth, the shell structure that makes the cost predictable is available to classical algorithms as well. Classical selected CI, not exact diagonalization alone, is the benchmark that a quantum computation of this ground state must beat.

Our analysis has limitations. The Porter--Thomas law and the near-saturation of the bound are established numerically for $N\le24$; a large-$N$ derivation, for instance from the replica structure of the size distribution, would be valuable. The largest sizes rest on few disorder realizations, one at $N=24$, two at $N=20$ and $22$, and three per size for the sparse models. At $N\le24$ the measured growth of $K_{0.99}$ is still $1.4$--$2.2$ times faster than $\kappa_\infty$, so the asymptotic exponent rests on the growth of $S_1$ and on \cref{cor:kappa}, not on a direct observation. The Krylov-sampling overhead relative to the oracle subspace was measured only up to $N=20$, and the comparison with classical selection only up to $N=20$ (one realization at $N=20$); whether the overhead is subexponential is not known. The $Q=2$ sector was checked only up to $N=16$. Hardware noise was modeled phenomenologically, without amplitude damping. The hardware runs used classically trained circuits rather than Krylov evolution. The gate counts of \cref{sec:resources} are not a fault-tolerant resource estimate. Finally, our analytical statements assume dense Gaussian couplings; for the sparse SYK models that make the circuits affordable we have only the numerical subspace sizes of \cref{tab:sparse}, and they should be analyzed in the same way.

The size-basis formulation suggests several extensions. The real-time states sampled by SKQD spread over the Lanczos basis of $\Iket$, and this spread defines the spread complexity of $\Iket$ under $H$~\cite{Balasubramanian2022,Parker2019}. In the size basis, the Lanczos chain of $\Iket$ starts as a ladder in operator size: the first Lanczos vector contains only strings of size four, and at $N=16$, $\mu=0.16$ the mean size of the $n$-th vector is $4$, $6.2$, and $7.1$ for $n=1,2,3$. It saturates at the random value $N/2$ after about four steps. The spread of $\Iket$ in Krylov space and the growth of operator size are thus related but distinct: the Lanczos vectors reach the random size $N/2$, whereas the time-evolved Krylov states stay below the bound of \cref{eq:krylovbound}. Quantum Krylov methods for this model connect directly to the operator-growth and Krylov-complexity program~\cite{Nandy:2024evd,Rabinovici:2025otw,Jeong:2026gdc}. The same subspace contains low-lying excited states, so the towers of conformal descendants identified in Refs.~\cite{MaldacenaQi2018,SantosSuarez2026}, and finite-temperature properties, can be targeted with the same samples. Size-winding and teleportation diagnostics~\cite{Brown2023,Nezami2023} can be evaluated directly on the SKQD ground state. Other coupled holographic models, such as coupled complex or supersymmetric SYK models, admit analogous size encodings. More generally, the lesson that the measurement basis should be chosen so that the samples are physical observables, here operator sizes, should apply to quantum diagonalization of other holographic and strongly correlated systems.

\begin{acknowledgments}
This work has been supported by an appointment to the JRG Program at the APCTP through the Science and Technology Promotion Fund and Lottery Fund of the Korean Government and by the Korean Local Governments -- Gyeongsangbuk-do Province and Pohang City.
Claude (Anthropic; Fable 5.2 and Opus 5.5) was used to assist with developing and verifying the mathematical results and proofs, checking the authors' calculations, and editing the manuscript. The authors take full responsibility for the content of this article.
We also acknowledge the use of IBM Quantum services for this work. The views expressed are those of the authors and do not reflect the official policy or position of IBM or the IBM Quantum team.
\end{acknowledgments}

\appendix
\crefalias{section}{appendix}

%%%%%%%%%%%%%%%
%
%%%%%%%%%%%%%%%
\section{Fermionic frames and exact diagonalization up to $N=24$}
\label{app:frames}

\emph{Size frame.} The qubit encoding of \cref{sec:sizebasis} uses Jordan--Wigner (JW) Majoranas in the interleaved order $(L_1,R_1,L_2,R_2,\dots)$, $\gamma_{2j}=\sqrt2\psi_L^j$, $\gamma_{2j+1}=\sqrt2\psi_R^j$. We call it frame $A$.

\emph{Left/right frame.} Entanglement and fast linear algebra are easiest in a frame $B$ in which all left Majoranas precede all right ones, so that the Hilbert space factorizes as $\mathcal H_L\otimes\mathcal H_R$ with $L$ on the first $N/2$ qubits. The two frames are related by the fermionic Gaussian unitary $W=\prod U_k$ built from adjacent Majorana swaps $U_k=(1+\gamma_k\gamma_{k+1})/\sqrt2$, applied in bubble-sort order to move every $L$ Majorana in front of every $R$ Majorana. One checks $U_k\gamma_kU_k^\dagger=-\gamma_{k+1}$ and $U_k\gamma_{k+1}U_k^\dagger=\gamma_k$. Tracking these signs through the $N(N-1)/2$ swaps gives, in frame $B$,
\begin{equation}
\psi_L^j=\frac{\gamma_j}{\sqrt2},\qquad \psi_R^j=(-1)^{N-1-j}\,\frac{\gamma_{N+j}}{\sqrt2},
\end{equation}
for $j=0,\dots,N-1$ (in this appendix indices are counted from zero). Hence $H_L=h_L\otimes\one$ and $H_R=\one\otimes h_R$, where $h_L=\sum J_{ijkl}\chi_i\chi_j\chi_k\chi_l/4$ and $h_R$ is the same sum with an extra sign $(-1)^{i+j+k+l}$, both acting on $N/2$ qubits with JW Majoranas $\chi$. The coupling becomes $\frac{i\mu}2\sum_js_j(\chi_jP)\otimes\chi_j$ with $s_j=(-1)^{N-1-j}$ and $P$ the parity of the left register. Each swap acts on at most two neighboring qubits: $\gamma_{2q}\gamma_{2q+1}=iZ_q$ and $\gamma_{2q+1}\gamma_{2q+2}=iX_qX_{q+1}$. Applying $W$ or $W^\dagger$ to a $2^N$-component vector therefore costs $O(N^2 2^N)$ elementary operations without any index arrays.

\emph{Block-dense matrix-vector product.} In frame $B$ a state is a $D\times D$ matrix $M$ with $\ket\psi=\sum_{r,l}M_{rl}\ket l_L\ket r_R$, and $(O_L\otimes\one)\ket\psi\leftrightarrow MO_L^T$, $(\one\otimes O_R)\ket\psi\leftrightarrow O_RM$. In the even-parity sector $M$ is block diagonal in the register parities, $M=M_{ee}\oplus M_{oo}$, and $h_{L,R}$ are block diagonal as well. Applying $H$ costs four dense $(D/2)\times(D/2)$ complex matrix products plus $N/2$ structured block permutations for the coupling, which become axis reversals after a suitable labeling of the parity blocks. At $N=24$ ($D=4096$) one product takes $\approx5$\,s on two CPU cores. Ground states were obtained by implicitly restarted Lanczos (ARPACK) started from $\Iket$, which restricts the iteration to the $Q=0$ sector, to a residual tolerance of $10^{-10}$. All results were validated against sparse exact diagonalization in frame $A$ for $N\le14$: energies agree to $10^{-14}$, ground-state overlaps to $10^{-14}$, and entanglement entropies to $10^{-11}$.

\emph{The $Q=2$ sector.} Lanczos started from $\Iket$ never leaves the $Q=0$ sector, so we computed the lowest $Q=2$ eigenvalue separately with an independent sparse code in the size basis, for $8$ realizations at $N=8$ and $12$ and $3$ at $N=16$ (\cref{tab:gap}); the odd sectors were checked for $N\le12$. The gap is positive in every realization. At $N=12\equiv4\pmod8$ it becomes small at weak coupling. For $N=4$, which belongs to the same symmetry class, the gap is known exactly and closes as $\mu^2$ at fixed coupling (\cref{app:N4}).

\begin{table}[t]
\caption{Gap $E_0(Q{=}2)-E_0(Q{=}0)$ between the lowest states of the $Q=2$ and $Q=0$ sectors: mean over realizations, with the smallest value in parentheses.}
\label{tab:gap}
\begin{ruledtabular}
\begin{tabular}{l lll}
$\mu/J$ & $N=8$ & $N=12$ & $N=16$\\
\hline
0.01 & 0.113 (0.048) & 0.0023 (0.0014) & 0.029 (0.025)\\
0.04 & 0.109 (0.053) & 0.028 (0.020) & 0.031 (0.028)\\
0.08 & 0.106 (0.062) & 0.076 (0.063) & 0.073 (0.064)\\
0.16 & 0.145 (0.125) & 0.176 (0.158) & 0.197 (0.182)\\
0.32 & 0.369 (0.336) & 0.405 (0.388) & 0.448 (0.435)\\
0.64 & 0.961 (0.926) & 0.979 (0.959) & 1.016 (1.006)\\
\end{tabular}
\end{ruledtabular}
\end{table}

\emph{Observables.} The TFD fidelity is maximized over $\beta$ using the eigendecomposition of $h_L$: $\braket{\TFD_\beta}{G}=\sum_e w_e\,[V^T M_I^\dagger M_GV^*]_{ee}$ with $w_e=e^{-\beta(E_e-E_{\min})/2}$, where $M_I$ is the frame-$B$ matrix of $\Iket$ and $h_L=V\,\mathrm{diag}(E_e)V^\dagger$. The entanglement spectrum is given by the singular values of $M_{ee}$ and $M_{oo}$. Size-basis quantities ($p_x$, $p_n$, $S_1$, $K_\epsilon$) are obtained after mapping back to frame $A$ with $W^\dagger$. Krylov states for SKQD are propagated in frame $B$ with a Chebyshev expansion of $e^{-iH\delta t}$ accurate to $10^{-13}$, using the extremal eigenvalues of $H$ in the $Q=0$ sector.

%%%%%%%%%%%%%%%
%
%%%%%%%%%%%%%%%
\section{Schwinger--Dyson equations}
\label{app:SD}

With $J^R=J^L$ and $q=4$, the large-$N$ equations for $G_{ab}(\tau)=\langle\mathcal T\psi_a(\tau)\psi_b(0)\rangle$ are
\begin{equation}
\begin{gathered}
\Sigma_{ab}(\tau)=J^2G_{ab}(\tau)^3,\\
G(i\omega_n)^{-1}=-i\omega_n\one+K-\Sigma(i\omega_n),
\end{gathered}
\end{equation}
with $K=\begin{pmatrix}0&i\mu\\-i\mu&0\end{pmatrix}$. The $\mathbb Z_4$ symmetry implies $G_{RR}=G_{LL}\equiv g$ and $G_{RL}=-G_{LR}\equiv-\tilde g$, so that with $a_n=-i\omega_n-\Sigma_{LL}$ and $b_n=i\mu-\Sigma_{LR}$ one has $g=a_n/(a_n^2+b_n^2)$ and $\tilde g=-b_n/(a_n^2+b_n^2)$. We discretize $[0,\beta)$ with $2^{17}$ ($\beta=200$) or $2^{18}$ ($\beta=500$) points, transform with fast Fourier transforms on the fermionic Matsubara grid, and subtract the free tail $1/(-i\omega_n)$ analytically. For $\mu\gtrsim0.15$ damped fixed-point iteration converges. At smaller $\mu$ it stalls, so we follow the wormhole branch by continuation in $\mu$ from $\mu=1.28$ and solve each point by Newton--Krylov iteration on the residual to $\|\cdot\|_\infty<10^{-10}$. Observables:
\begin{gather}
f=\frac12+i\,\tilde g(0^+),\nonumber\\
\frac{\langle H_L+H_R\rangle}N=-\frac{J^2}{4}\int_0^\beta d\tau\,\big(2g^4+2\tilde g^4\big),\nonumber\\
\frac EN=\frac{\langle H_L+H_R\rangle}N+\mu\Big(f-\frac12\Big).
\end{gather}
Checks: for $J=0$ the solution gives $f=0$ and $E/N=-\mu/2$; for $\mu=0$ it reproduces the single-SYK ground-state energy per Majorana $\varepsilon_0=-0.04063$ (so that $E/N=2\varepsilon_0$ for the coupled system) and the conformal $G_\beta(\beta/2)$; and the numerical derivative $\partial_\mu E/N$ agrees with $f-\frac12$ to $2\times10^{-4}$, as required by \cref{eq:HF}. The single-fermion gap is read off from the exponential decay of $g(\tau)$. Results at $\beta J=200$ and $500$ agree to within $3\times10^{-4}$ in $f$ and $4\times10^{-5}$ in $E/N$ for $\mu\ge0.01$, so they represent the ground state. The figures use $\beta J=200$ with $2^{16}$ points, which changes $f$ by less than $3\times10^{-4}$.

%%%%%%%%%%%%%%%
%
%%%%%%%%%%%%%%%
\section{Proofs}
\label{app:proofs}

\emph{\Cref{thm:bound}.} The chain rule gives \cref{eq:Bdef}. For $0\le n\le N$, $\ln\binom Nn\le Nh(n/N)$, a standard consequence of $\binom Nn f^n(1-f)^{N-n}\le1$ at $f=n/N$. Concavity of $h$ gives $\sum_np_nNh(n/N)\le Nh(\bar n/N)=Nh(f)$. In the $Q=0$ sector the size takes at most $\lfloor N/4\rfloor+1$ values, so $H(\{p_n\})\le\ln(N/4+1)$. $\square$

\emph{\Cref{cor:kappa}, lower bound.} Fix $0<\epsilon<1$, set $\eta=(1-\epsilon)/2$, and let $W=\{n:|n-fN|\le t\}$ with $t=[\Var(\cN)/\eta]^{1/2}$. By Chebyshev's inequality the shells outside $W$ carry a total weight of at most $\eta$, so any set $\cS$ with $\sum_{x\in\cS}p_x\ge1-\epsilon$ captures a weight of at least $1-\epsilon-\eta=\eta$ within $W$. Let $\alpha_n$ be the fraction of the weight of shell $n$ captured by $\cS$, and $\delta_n$ the fraction of its configurations in $\cS$. By the Cauchy--Schwarz inequality, $\alpha_n\le[\delta_nM_2(n)]^{1/2}$, so $\delta_n\ge\alpha_n^2/\bar M_2$. Using $\sum_np_n^2\le1$ and Cauchy--Schwarz once more,
\begin{equation}
\begin{split}
|\cS|&\ge\sum_{n\in W}\binom Nn\,\delta_n\;\ge\;\frac{\min_{n\in W}\binom Nn}{\bar M_2}\Big(\sum_{n\in W}p_n\alpha_n\Big)^{\!2}\\
&\ge\frac{(1-\epsilon)^2}{4\bar M_2}\,\min_{n\in W}\binom Nn .
\end{split}
\end{equation}
For $0<f_\infty<\frac12$ and $\Var(\cN)=O(N)$, $\min_{n\in W}\ln\binom Nn\ge Nh(f)-O(\sqrt N)$, so $\ln K_\epsilon\ge Nh(f)-O(\sqrt N)$ and $\kappa\ge h(f_\infty)/\ln2$ for every fixed $\epsilon$; for $f_\infty=0$ the upper bound already gives $\kappa=0$. With the upper bound this proves \cref{cor:kappa}. For the Porter--Thomas law $M_2=3$. $\square$

\emph{\Cref{eq:renyi2}.} With $AA^\dagger=\sum_{x,y}\psi_x\psi_y^*\Gamma_x\Gamma_y^\dagger =\sum_uC_u\Gamma_u$ and $D^{-1}\tr(\Gamma_u\Gamma_v^\dagger)=\delta_{uv}$, $\tr\rho_L^2=D^{-2}\tr\big(AA^\dagger(AA^\dagger)^\dagger\big)=D^{-1}\sum_u|C_u|^2$. Normalization gives $C_\emptyset=1$, so $\tr\rho_L^2\ge1/D$, with equality for a single configuration. $\square$

\emph{\Cref{eq:krylovbound}.} $\bra I(H_L+H_R)\Iket=D^{-1}\tr(2h_L)=0$ and $\bra IH_{\rm int}\Iket=-\mu N/2$. Energy is conserved, and $\langle H_L+H_R\rangle_t\ge2\Esyk$ because $H_L$ and $H_R$ commute and have the same spectrum. $\square$

%%%%%%%%%%%%%%%
%
%%%%%%%%%%%%%%%
\section{SKQD emulation and noise model}
\label{app:emul}

\emph{Sampling.} For each Krylov state we draw $M$ bitstrings from its exact size-basis distribution restricted to $Q=0$. The subspace $\cS$ is the union over $k$. $H_\cS$ is assembled directly in the size basis from \cref{eq:z4} by applying each quartic term to every configuration in $\cS$ and keeping the images that lie in $\cS$. The \emph{oracle} subspace of the same size keeps the $|\cS|$ configurations with the largest exact ground-state weights. It maximizes the captured weight $\|P_\cS\ket G\|^2$ at a given subspace size, and hence the largest fidelity that any vector in the subspace can reach.

\emph{Classical baselines (\cref{tab:classical}).} An independent code builds the Hamiltonian directly in the size basis from \cref{eq:z4} in the $Q=0$ sector; it was validated against a brute-force $2^N$ construction at $N=8$, and its disorder realizations differ from those of \cref{sec:results}. Size truncation orders the configurations by size, randomly within each shell, and keeps the first $|\cS|$. The CIPSI-type selection starts from $\cS=\{\Iket\}$, diagonalizes $H_\cS$, adds the $\max(4,|\cS|/4)$ external configurations with the largest $|\bra xH\ket{\psi_\cS}|/|E_\cS-H_{xx}|$, and repeats until the infidelity falls below $10^{-4}$. SKQD uses $d=16$ and $\delta t=\pi/(E_{\max}-E_0)$, with $M$ shots per state on a geometric grid from $2$ to $60\,\dsec$; ideal sampling draws $M$ shots directly from $|g_x|^2$. Subspace sizes and shot numbers at infidelity $10^{-2}$ are interpolated log--log between grid points. At $N=20$ a matrix-free version of the same code (one realization) compares the oracle with selected CI only, adding $30\%$ of $|\cS|$ per step; its eigensolver residuals are below $2\times10^{-7}$.

\emph{Trotterization.} At $N=16$ we implement first-order Trotter steps at the gate level in frame $A$: for each $(ijkl)$ the two commuting Pauli strings $P_X^{ijkl}$ and $P_X^{ijkl}Z_iZ_jZ_kZ_l$ of \cref{eq:z4} are exponentiated in lexicographic order, followed by the exact diagonal factor $e^{-iH_{\rm int}\tau}$. A Krylov step $\delta t$ uses $r$ Trotter steps of size $\delta t/r$.

\emph{Noise.} We model the hardware as a global depolarizing channel after each Krylov circuit, with signal fraction $F_k=F^k$ for the $k$-th Krylov state, so deeper circuits are noisier. This is followed by independent readout bit flips with probability $0.01$ per qubit. A fraction $F_k$ of the shots is drawn from $|\langle x|\psi_k\rangle|^2$, and the rest is drawn uniformly from all $2^N$ bitstrings. We compare three post-processing rules. (a) No filter. (b) $\mathbb Z_4$ post-selection. (c) $\mathbb Z_4$ post-selection followed by a self-consistent size window: diagonalize once, set $n_{\rm cut}$ to the smallest size below which the SKQD vector has weight $1-10^{-6}$, discard larger sizes, and diagonalize again.

%%%%%%%%%%%%%%%
%%%%%%%%%%%%%%%
\section{Exact solution at $N=4$}
\label{app:N4}

For $N=4$ the model can be solved by hand. Each side has four Majorana fermions and a single interaction, with coupling $J_{1234}$, and the four left--right pairs form four qubits. By \cref{eq:z4}, $H_L+H_R$ vanishes on strings of odd size and maps each string of even size to its complement with amplitude $\pm J_{1234}/2$, while the coupling $\mu(\cN-2)$ is diagonal. The $16$ states therefore separate into blocks of one or two strings, with energies
\begin{equation}
\begin{aligned}
Q=0:&\quad \pm\tfrac12R,\qquad R=\sqrt{16\mu^2+J_{1234}^2},\\
Q=2:&\quad \pm\tfrac12|J_{1234}|\quad\text{(three states each)},\\
Q=1,3:&\quad -\mu,\,+\mu\quad\text{(four states each)}.
\end{aligned}
\label{eq:N4levels}
\end{equation}
For every $\mu>0$ the lowest level is $-R/2$, so the ground state is unique and has $Q=0$.

\emph{Ground state.} The $Q=0$ sector is spanned by $\ket{0000}=\Iket$ and $\ket{1111}$, with
\begin{equation}
H_{Q=0}=\begin{pmatrix}-2\mu&J_{1234}/2\\J_{1234}/2&2\mu\end{pmatrix}.
\label{eq:N4}
\end{equation}
The bitstring probabilities in the ground state are
\begin{equation}
p_{0000}=\frac12\left(1+\frac{4\mu}{R}\right),\qquad
p_{1111}=\frac12\left(1-\frac{4\mu}{R}\right)=f .
\label{eq:N4prob}
\end{equation}
At large $\mu$ a single string carries almost all the weight, $p_{1111}\simeq J_{1234}^2/64\mu^2$, and as $\mu\to0$ the weight is shared equally by all strings of the sector. This is the loss of sparsity of \cref{sec:sparsity} in its simplest form; with only two strings, $N=4$ says nothing about the growth of $K_\epsilon$ with $N$. The ground state is exactly a TFD, \cref{eq:tfd}, with
\begin{equation}
\sinh\frac{\beff|J_{1234}|}{4}=\frac{|J_{1234}|}{4\mu},
\label{eq:N4beta}
\end{equation}
which gives $\beff\simeq1/\mu$ at large $\mu$, as in \cref{fig:baseline}(b).

\emph{Gap to the $Q=2$ sector.} From \cref{eq:N4levels},
\begin{equation}
E_0(Q{=}2)-E_0(Q{=}0)=\frac{R-|J_{1234}|}2=\frac{8\mu^2}{R+|J_{1234}|},
\label{eq:N4gap}
\end{equation}
which is positive for every $\mu>0$ and tends to $4\mu^2/|J_{1234}|$ for $\mu\ll|J_{1234}|$. At $\mu=0$ the ground level is fourfold degenerate, with one state in the $Q=0$ sector and three in the $Q=2$ sector. The $Q=2$ strings are half filled, so $\mu$ does not shift them. The $Q=0$ state is then an equal superposition of $\ket{0000}$ and $\ket{1111}$, whose energies $\mp2\mu$ cancel at first order, so it is lowered only at second order in $\mu$. We find the same degeneracy, one $Q=0$ and three $Q=2$ states, in the decoupled ground level at $N=12$, which explains the small gap at weak coupling in \cref{tab:gap}. At $N=8$ this level is a single $Q=0$ state, and the gap stays finite as $\mu\to0$.

%%%%%%%%%%%%%%%
%
%%%%%%%%%%%%%%%
\bibliographystyle{apsrev4-1}
\bibliography{references}

\end{document}